%% file: main.tex
\documentclass[11pt,letterpaper]{article}
\usepackage{graphicx}
\usepackage{xcolor}
\usepackage{tikz}
\usepackage[T1]{fontenc}
\usepackage{times}
\usepackage{fullpage}
\usepackage{amsmath}
\usepackage{mathtools}
\usepackage{amsfonts}
\usepackage{amsthm}
\usepackage{url}
\usepackage[numbers]{natbib}
\makeatletter
\def\alphanatlabel#1#2#3#4(@)(@)\@nil#5{%
  \NAT@wrout{#1}{#2}{#3}{#4}{#5}}
\makeatother
\usepackage[hidelinks]{hyperref}
\usepackage{cleveref}

\newtheorem{theorem}{Theorem}[section]
\newtheorem{proposition}[theorem]{Proposition}
\newtheorem{lemma}[theorem]{Lemma}
\newtheorem{corollary}[theorem]{Corollary}

\newtheorem{fact}[theorem]{Fact}
\crefname{fact}{fact}{facts}
\Crefname{fact}{Fact}{Facts}

\theoremstyle{definition}
\newtheorem{definition}[theorem]{Definition}

\theoremstyle{remark}

\newcommand{\NP}{\mathsf{NP}}
\newcommand{\RP}{\mathsf{RP}}

\title{d-DNNF is Not Polynomially Closed Under Negation}

\author{%
Marcelo Arenas\thanks{Universidad Catolica de Chile. \texttt{marenas@uc.cl}.} \quad
Oliver Broadrick\thanks{University of California, Los Angeles. \texttt{obroadrick@cs.ucla.edu}.} \quad
Vincent Liew\thanks{Category Labs. \texttt{vliew@vliew.com}.} \quad
Guy Van den Broeck\thanks{University of California, Los Angeles. \texttt{guyvdb@cs.ucla.edu}.}%
}

\date{}

\begin{document}

\begingroup
\makeatletter
\let\@fnsymbol\@arabic
\makeatother
\maketitle
\endgroup

\begin{abstract}
Deterministic decomposable negation normal form (d-DNNF) is a
Boolean circuit class that supports exact model counting
and underlies a range of algorithms from areas including database
theory, constraint satisfaction solving, and probabilistic inference.
Whether the size of a d-DNNF can increase superpolynomially when
negated has been a well known open problem for over twenty-five years \citep{DM01,DM02}.
We fully resolve this question by exhibiting a Boolean function
in $n$ variables with d-DNNFs of size $O(n)$ whose negation requires
even general DNNF size $2^{\Omega(n)}$.
The separation is optimal up to the constant in the exponent among
functions that depend on all their variables.
The function is constructed from an expander graph, and the lower
bound is proved using a connection to multi-partition
communication complexity.

We also prove a quasipolynomial separation for structured decomposable circuits:
there is a Boolean function with structured d-DNNFs of size $O(n)$ whose
negation requires general DNNF size $n^{\Omega(\log n)}$.
This result relies on a new lifting theorem that transfers fixed-partition
rectangle cover lower bounds to the multi-partition model, combined
with known constructions of unambiguous DNFs.
Our results imply succinctness separations for a range of
models under negation or complementation, including
unambiguous finite automata, improving on the separation of G{\"o}{\"o}s, Kiefer, and Yuan (2022),
and unambiguous context-free grammars, answering an open question asked by Mengel and Vinall-Smeeth (2025).
The multi-partition lifting theorem may be of independent interest.

Finally, we give a completely elementary proof that there is no polynomial
time algorithm that negates d-DNNFs, unless $\NP=\RP$.
\end{abstract}

\clearpage
\tableofcontents
\clearpage

\section{Introduction}\label{sec:introduction}

A basic question in computer science is how to design succinct
representations of Boolean functions that allow efficient algorithms for
computing queries and transformations of the represented function.
For operations such as satisfiability testing, model counting, and many basic transformations,
our best answers to this question take the form of certain restricted classes of Boolean circuits.
For the central such class of d-DNNFs~\citep{amarilli2024circus,BNAH23,DM02,JS11}, the simple question of whether size can increase superpolynomially under negation is a longstanding open question~\citep{DM01,DM02}.
We fully settle the question in this paper by proving an exponential separation for an explicitly given Boolean function.

A circuit in negation normal form (NNF, also called a De Morgan circuit)
is a Boolean circuit with fan-in two AND and OR gates and whose leaves
are labeled by literals (variables or negated variables).
A decomposable NNF (DNNF) is one in which every AND gate has the property
that the subcircuits rooted at its children are defined on
disjoint sets of variables.\footnote{This is the Boolean circuit analogue
of \emph{syntactic multilinearity} in arithmetic circuit complexity.}
A deterministic DNNF (d-DNNF) is one in which every OR gate has the
property that at most one of its children evaluates to $1$ on any input~\citep{DM02}.

d-DNNFs are among the most influential tractable circuit classes~\citep{amarilli2024circus,BNAH23,DM02,JS11}.
They support exact counting of the number of satisfying assignments of a Boolean function~\citep{DM02}.
For example, one prominent approach to solving \#SAT is to
compile the input CNF into an equivalent d-DNNF and then
perform model counting in polynomial time in the size of the d-DNNF~\citep{BNAH23}.
Weighted model counting and sampling extend this approach to Bayesian inference~\citep{CD08}, probabilistic databases~\citep{JS11}, and probabilistic programming~\citep{FBRSGTJR15,AHM24}.
Moreover, d-DNNFs underlie parameterized counting algorithms~\citep{CSZ24} and efficient database query enumeration~\citep{ABJM17}.
They also support belief revision and model-based diagnosis~\citep{D01}, explanations of machine-learning predictions~\citep{ABBM23,BLSS22,HCMPM23}, and automated planning~\citep{PBDG05}.
Applications in hardware and software include reliability analysis~\citep{LLHMH10} and software configuration~\citep{SRHTS24}.

One would therefore like to understand the d-DNNF size of different Boolean
functions and how it can change under basic operations.
In particular, computing the negation of a d-DNNF as a d-DNNF enables
algorithms that require d-DNNF input to operate on the complemented function.
For example, some SAT-based approaches to explaining classifiers require d-DNNFs for both the classifier and its complement~\citep{HCMPM23}.
Such negations also arise when using CNF-to-d-DNNF compilers for DNF inputs~\citep{WH06} and in constructions for probabilistic database queries~\citep{MO18}.
Efficient complementation within restricted subclasses of d-DNNFs, such as (oblivious) read-once branching programs,
already supports inference in probabilistic logic programs~\citep{VBKMR16}, symbolic model checking~\citep{BCMDH92}, and neural-network robustness analysis~\citep{SSDC20}.

The d-DNNF size of a Boolean function $f$ is the minimum number of gates in a d-DNNF computing $f$.
While many tractability properties of d-DNNFs are well understood,
whether d-DNNF size can blow up superpolynomially under negation
has remained a notorious open problem \citep{DM01,DM02}.
Our main result is an optimal exponential separation between
the d-DNNF size of an explicit function and its negation.

\begin{theorem}[Exponential Separation]\label{thm:main-exp}
For infinitely many $n\in \mathbb{N}$, there is a
function $f:\{0,1\}^n\to\{0,1\}$
such that $f$ is computable by a d-DNNF of size $O(n)$
but
every DNNF computing $\neg f$ has size $2^{\Omega(n)}$.
\end{theorem}

The lower bound holds even if the representation of the complement need not be deterministic.
This exponential separation is optimal among functions that
depend on all their variables, up to the constant in the exponent.
Previously no superpolynomial separation was known~\citep{vinall2024structured}.
Our proof first constructs a novel and simple function from a suitable expander graph.
The lower bound is then proved using a known connection to the
multi-partition variant of communication complexity theory \citep{bova2016knowledge,vdurivs2001multipartition}.
The existence of an exponential separation of the corresponding
multi-partition communication complexity measures is itself an interesting
result, giving a possibly surprising difference between the fixed- and multi-partition
models (see \Cref{sec:discussion}).

A d-DNNF is \emph{structured decomposable} if, roughly speaking,
every AND gate over the same set of variables partitions its
variables between its children in the same way~\citep{amarilli2024circus}.
This condition is widely used in knowledge compilation and symbolic
verification, where it facilitates the construction and combination
of Boolean representations and supports efficient operations on
them~\citep{B86,BCMDH92,vinall2024structured}.
Structured d-DNNFs are also intimately related to classes
of unambiguous finite automata~\citep{amarilli2024circus}.
Our second result shows that a superpolynomial blowup in general DNNF size persists even when the input d-DNNF is structured.
We obtain a quasipolynomial separation using completely different techniques.
This structured separation will be crucial for our applications to automata and grammars.

\begin{theorem}[Quasipolynomial Separation for a Structured Input]\label{thm:main-quasi}
For infinitely many $n\in \mathbb{N}$, there is a
Boolean function $f:\{0,1\}^n\to\{0,1\}$
such that $f$ is computable by a structured d-DNNF of size $O(n)$
but every DNNF computing $\neg f$ has size $n^{\Omega(\log n)}$.
\end{theorem}

The lower bound holds even when the DNNF for $\lnot f$ is not required to be structured or deterministic.
\Cref{thm:main-quasi} provides an alternative resolution of the
longstanding question on polynomial closure of d-DNNF under negation~\citep{DM02,vinall2024structured},
since every structured d-DNNF is also a d-DNNF.
\citet{vinall2024structured} recently showed that there are Boolean functions with small structured d-DNNFs whose negation requires quasipolynomially larger structured DNNFs.
Our \Cref{thm:main-quasi} strengthens the result of \citet{vinall2024structured} by proving the lower bound against general DNNF rather than structured DNNF.
To prove \Cref{thm:main-quasi}, we first prove a
lifting theorem (\Cref{thm:lift}) which shows how to translate Boolean functions
with high fixed-partition complexity into functions with high
multi-partition complexity.
To the best of our knowledge, this is the first generic lifting theorem of this kind,
and it may be of independent interest.
The separation in \Cref{thm:main-quasi} is also quantitatively best
possible for a structured input using known techniques,
which we discuss in \Cref{sec:discussion}.

While developing our unconditional separations, we found a very simple conditional proof that no polynomial-time algorithm can compile the negation of a d-DNNF into an equivalent d-DNNF. The argument relies on the widely believed assumption that $\NP\ne\RP$: the existence of such an algorithm would yield a deterministic polynomial-time reduction from 3-CNF-SAT to the complement of polynomial identity testing, implying $\NP=\RP$. Given its simplicity, we present the argument in \Cref{sec:conditional-lower-bound}.

The two separation results have implications for other classes of circuits, branching programs, automata, and grammars,
resolving open questions about succinctness and complementation.

\paragraph{Internal negation}
A d-D circuit generalizes a d-DNNF by allowing internal NOT gates,
while retaining decomposability and determinism.
d-D has been proposed numerous times since 2006 (under various names),
and the open question of whether d-D is more succinct than d-DNNF is well known \citep{WH06,JS11,BNAH23,ONNY25,GM25,GM27}.
We answer this question by showing that d-D can be exponentially more
succinct even than DNNF.
Since internal negation preserves polynomial-time model counting, these
smaller representations still support efficient counting.
Adding a single NOT gate to the small d-DNNF from \Cref{thm:main-exp} gives a
linear-size d-D circuit, whereas eliminating that gate requires exponential DNNF size.

\begin{corollary}[d-D Succinctness]\label{cor:intro-d-d}
For infinitely many $n\in \mathbb{N}$, there is a Boolean function
$f:\{0,1\}^n\to\{0,1\}$ computable by a d-D circuit of size $O(n)$,
while every DNNF computing $f$ has size $2^{\Omega(n)}$.
\end{corollary}

\paragraph{Automata and grammars}

Simple models of computation with unambiguous nondeterminism remain difficult to understand, with surprisingly basic questions still open. Recall that a nondeterministic machine is called unambiguous if there is at most one accepting computation on any input.
Not long ago, it was conjectured that the size blowup of an unambiguous finite automaton (UFA) under complementation could be bounded by a polynomial \citep{colcombet2012forms,colcombet2015unambiguity}.
This conjecture was refuted in 2018 when \citet{Ras18} showed a slightly superpolynomial separation between the UFA size of a given language and its complement.
Recently, \citet*{GKY22} improved the separation, showing that there are $n$-state UFAs whose complements require size $2^{\tilde{\Omega}(\log^2 n)}$ even for NFAs, where $\tilde{\Omega}(m)$ hides $\text{poly}(\log m)$ factors.
Meanwhile, the best known universal upper bound on the size of the complement of an $n$-state UFA is $\text{poly}(n)2^{n/2}$ \citep{jirasek2018operations,indzhev2022complementing}.
Closing this exponential gap is a well known open problem \citep{colcombet2022unambiguity}.

An unambiguous context-free grammar (uCFG) is one in which every string has at most one parse tree.
Unlike UFAs, which are closed under complementation from the perspective of computability, the complement of a language generated by a uCFG need not even be context-free \citep{martynova2023non}.
However, for finite languages, for example,
one would like to understand the worst case size blowup.
uCFGs for finite languages are also tightly related to algorithms and representations in database theory \citep{KMN25,MVS25}.
The question of worst-case size blowup of uCFGs for finite languages under complementation was recently posed by \citet{MVS25}.

We prove the following theorem which improves on the best known separation for UFAs under complementation and is the first separation for uCFGs computing finite languages under complementation.

\begin{theorem}\label{cor:ufa}
For infinitely many $s \in \mathbb{N}$, there exists an $n\in \mathbb{N}$ and a language $L\subseteq \{0,1\}^n$ decided by a UFA of size $s$ such that any CFG generating $\bar{L}=\{0,1\}^n\setminus L$ has size $2^{\Omega(\log ^2 (s))}$.
\end{theorem}

This strengthens the lower bound in \citep{GKY22} from NFA size to CFG size, and removes the poly-log factors.
Note that every NFA (respectively UFA) can be converted into a CFG (respectively uCFG) with at most a polynomial increase in size.
\Cref{cor:ufa} also gives the first answer to the question posed by \citet{MVS25} on the blowup of uCFGs under complementation.
The result also applies to unnamed factorized representations of database relations, through their correspondence with fixed-length grammars~\citep{KMN25}.

\paragraph{UFAs versus deterministic pushdown automata}
A deterministic pushdown automaton (DPDA) is a deterministic automaton that
reads its input from left to right and has access to a stack~\citep{Sip13}.
DPDAs decide deterministic context-free languages, a strict
superclass of the regular languages.
Thus every language decided by a UFA can also be decided by a DPDA.
However, for languages computable in both models, their succinctness
comparison is not clear.
A UFA has unambiguity, whereas a DPDA has a stack.
\citet[Corollary~3.5]{Sch78} showed that DPDAs can be superpolynomially
more succinct than UFAs,
but the other direction was posed and left open \citep[Table~3.1]{Sch78}.
We are not aware of any progress on this problem.
We show that a quasipolynomial increase in size is sometimes necessary.

\begin{corollary}\label{cor:intro-dpda}
For infinitely many $s\in\mathbb{N}$, there exists an $n\in \mathbb{N}$ and a language
$L\subseteq\{0,1\}^n$ decided by a UFA of size $s$ such that any DPDA
deciding $L$ has size $2^{\Omega(\log^2 s)}$.
\end{corollary}

\paragraph{Arithmetic circuits}

A monotone arithmetic circuit computes a polynomial over an ordered field, such as
$\mathbb{Q}$ or $\mathbb{R}$, using only indeterminates, nonnegative constants, addition, and multiplication.
It is well known that non-monotone arithmetic circuits can be exponentially
smaller than monotone arithmetic circuits, even for polynomials with
nonnegative coefficients~\citep{Val80,CDGM22,CFMSY25}.
We obtain a new separation along these lines.

We say a monomial $m$ occurs in a polynomial $p$ if the
coefficient of $m$ in $p$ is nonzero.

\begin{corollary}\label{cor:intro-generating}
For arbitrarily large~$n$, there is a multilinear polynomial $p$ in
$x_1,\ldots,x_n$ with $0/1$ coefficients computable by a monotone
arithmetic circuit of size~$O(n)$ and satisfying the following.
If $q$ is a multilinear polynomial in the same indeterminates such that
a multilinear monomial occurs in $q$
if and only if it does not occur in $p$, then any monotone arithmetic
circuit computing $q$ has size $2^{\Omega(n)}$.
\end{corollary}

In particular, $\prod_{i=1}^n(1+x_i)-p$ has a circuit of size~$O(n)$
using just one subtraction, but requires monotone circuits of
size~$2^{\Omega(n)}$.

\paragraph{Probabilistic circuits}
In artificial intelligence, many classes of probabilistic models can be commonly viewed
as certain classes of \emph{probabilistic circuits} \citep{choi2020probabilistic}, which
are models of probability distributions based on arithmetic circuits.
Analogues of properties such as determinism and structured decomposability in DNNFs are
also studied for probabilistic circuits and render various probabilistic
inference tasks tractable \citep{vergari2021compositional,de2021compilation}.
Our main results also imply separations for probabilistic circuits.

\begin{corollary}\label{cor:intro-probabilistic}
There are monotone decomposable probabilistic circuits $C$ for which the
uniform distribution $p$ on $C^{-1}(0)$ has the following size gaps:
\begin{enumerate}
\item[(i)] For arbitrarily large $n$, $C$ has $n$ variables and size $O(n)$, while every monotone decomposable circuit for $p$ has size $2^{\Omega(n)}$.
\item[(ii)] For arbitrarily large $s$, $C$ is structured and has size $O(s)$, while every monotone decomposable circuit for $p$ has size $s^{\Omega(\log s)}$.
\end{enumerate}
\end{corollary}

\bigskip

\noindent
\textbf{Organization of the paper.} \Cref{sec:techniques} gives an overview of the proof techniques, and \Cref{sec:preliminaries} introduces the preliminaries. \Cref{sec:conditional-lower-bound} gives the simpler conditional proof that d-DNNFs cannot be negated in polynomial time. \Cref{sec:exponential-separation} proves the exponential separation. \Cref{sec:quasipolynomial-sep} proves the quasipolynomial separation for structured d-DNNF inputs. \Cref{sec:discussion} discusses the limitations of the rectangle-cover approach for structured inputs. \Cref{sec:applications} develops the applications, and Section~9 concludes with open questions.

\section{Techniques}\label{sec:techniques}

\subsection{Multi-partition rectangle covers}

The central lower bound technique used in this work is the connection of DNNF size to multi-partition communication complexity \citep{bova2016knowledge}.
When the inputs are divided according to some \emph{fixed partition} and one considers the minimum number of combinatorial rectangles (with respect to that fixed partition), one obtains a complexity measure equivalent to the familiar \emph{nondeterministic two-party communication complexity} \citep{kushilevitz_nisan,rao2020communication}.
If instead one allows each rectangle in the cover to respect a possibly different balanced partition, one obtains a measure in the somewhat less prominent model of \emph{multi-partition communication complexity} \citep{vdurivs2001multipartition}.
The multi-partition model is used to prove lower bounds on a range of models of computation including read-once branching programs, monotone arithmetic circuits, and DNNFs \citep{vzak1984exponential,borodin1993lower,wegener2000branching,jukna2015lower,Val80,bova2016knowledge,mengel2016parameterized,beyersdorff2024proof,sauerhoff2003approximation,CFMSY25}.

To establish lower bounds on multi-partition communication complexity, several techniques are available.
In this work the very simple \emph{rectangle size} technique is used to prove a lower bound on the number of balanced rectangles covering $f^{-1}(b)$ for some $b\in \{0,1\}$.
(See, e.g., \citet{kushilevitz_nisan} for a textbook treatment in the fixed-partition setting.)
Namely, one fixes a measure on the inputs in $f^{-1}(b)$
and argues that any balanced rectangle can capture only a small fraction of the mass under this measure; thus any rectangle cover requires many rectangles.
Beyond this high level technique, the proofs for the exponential and quasipolynomial separations are quite different.
We discuss them each separately next.

\subsection{Exponential separation}

Consider a simple graph $G$ on $n$ vertices, and view $x\in \{0,1\}^n$ as
the indicator vector of a subset of the vertices.
Let $f_G:\{0,1\}^n\to \{0,1\}$ be given by $f_G(x)=1$ if and only
if the subset of vertices indicated by $x$ is an independent set in $G$.
It has been known for over a decade that when $G$ is an expander graph,
$f_G$ requires exponential DNNF
size \citep{bova2014strongly,capelli2016structural}.\footnote{\citep{bova2014strongly} actually
considered vertex covers rather than independent sets, but the resulting
function is the same up to negating the input variables, which does not
change the DNNF size.}
However, $\lnot f_G$ is not expected to have small d-DNNF size, and
so this does not apparently help with the d-DNNF negation question.
The key insight is that there is a simple way to modify the definition
of $f_G$ such that a similar lower bound holds, but nonetheless
its negation has a small d-DNNF.
Our lower bound proof looks quite different from that in
\citep{bova2014strongly,capelli2016structural} or the closely related \citep{razgon2014no}.
Although using similar core ideas, ours benefits from the
simplified perspective of multi-partition communication
complexity whose connection
to DNNF was exposited shortly after these papers \citep{bova2016knowledge}.
The new function also requires $k$-edge-colorability of its defining expander,
which can be arranged.

We remark that the exponential separation may come as a surprise to some.
In particular, we prove an exponential separation between the
multi-partition disjoint rectangle cover number of a function
and its negation.
On the other hand, in the fixed partition setting, the analogous
complexity measures are known to be at most quasipolynomially separated.
We discuss this difference in \Cref{sec:discussion}.

\subsection{Quasipolynomial separation}\label{sec:techniques-quasi}

One high level approach to proving lower bounds against a powerful computational model is to first prove a lower bound in a weaker model and then show how to lift the lower bound from the weaker model to the stronger model.
For example, this can involve showing how, given a function with high complexity in the weaker model, to construct a function with high complexity in the stronger model.
This was the approach taken by \citet{vinall2024structured} to show that structured d-DNNF is not closed under negation.
Specifically, known separations in a fixed-partition model were lifted to prove a separation in a best-partition model corresponding to structured d-DNNF using a known lifting idea \citep{knop2017ips,segerlind2008relative,knop2018diptych}.
Whereas the best-partition model suffices to establish lower bounds on structured DNNFs, extending this approach to general DNNFs would require a method of lifting to the stronger multi-partition model.

We prove such a generic lifting theorem which maps functions with high fixed-partition complexity to functions with high multi-partition complexity.
Actually the lift is quite simple: variables of the function are replaced with a (slightly) larger set of variables which is then transformed back down to the original number of variables via a suitable pseudorandom linear transformation. Intuitively, the linear transformation guarantees that information about any original input variable is spread out among many of the new variables.
A quasipolynomial separation of d-DNNF under negation follows immediately by taking as input to the lifting theorem any one of a number of existing functions witnessing separations in the fixed partition model.

While quantitatively weaker, this quasipolynomial separation has an advantage over the exponential separation in that the separating function $f$ has small \emph{structured} d-DNNF size, while its negation still requires quasipolynomially larger even general DNNF size. (The structuredness in this separation lends itself to some applications discussed next.)
It is natural to ask at this point whether we could hope to improve a separation of this kind (with a structured input) beyond quasipolynomial.
In \Cref{sec:discussion}, we observe that the existing approach can show at most a quasipolynomial separation.
In fact, we show that the separation implied by our lifting theorem is best-possible using these methods.
This highlights a substantial difference between the fixed-partition and multi-partition settings which we discuss in \Cref{sec:discussion}.

\subsection{Corollaries}

One way to understand the definition of DNNFs and d-DNNFs is that they are (generalizations of) the kinds of Boolean circuits that arise when one translates various classes of finite automata and grammars into Boolean circuits.
This perspective leads to some corollaries of our main results.
In particular, our lower bounds on DNNF size imply lower bounds for any model that efficiently translates to DNNF, including nondeterministic finite automata, nondeterministic read-once branching programs, and context-free grammars.
In this way, our main separations imply similar separations for a number of related models.
Most of the arguments are direct, relying on simple translations.

\section{Preliminaries}\label{sec:preliminaries}

We denote $[n]=\{1,2,\ldots,n\}$. For a set $X$, we write $\{0,1\}^X$ for the set of all functions from $X$ to $\{0,1\}$.

\subsection{DNNFs}

An NNF (Negation Normal Form\footnote{Also called a De Morgan circuit.}) is a Boolean circuit with fan-in two $\land$ and $\lor$ gates and each of whose input gates is labeled by a variable or its negation.
An $\land$-gate is \emph{decomposable} if the subcircuits rooted at its children mention disjoint sets of variables.
A Decomposable NNF (DNNF) is an NNF in which every $\land$-gate is decomposable.
An $\lor$-gate is \emph{deterministic}
if on any assignment to the circuit variables, at most one of its children evaluates to $1$.
A deterministic DNNF (d-DNNF) is a DNNF in which every $\lor$-gate is deterministic.
The \emph{size} of an NNF is its number of gates. The DNNF (resp., d-DNNF) size of a Boolean function $f$ is the least size of a DNNF (resp., d-DNNF) computing $f$.

\subsection{Rectangle covers}

Let $X$ be a finite set of variables.
A bipartition $(A,B)$ of $X$ is \emph{balanced} if $|A|,|B|\ge |X|/3$.
A \emph{(combinatorial) rectangle} with respect to a partition $(A,B)$ of $X$ is a set of the form $R=S\times T$ where $S\subseteq \{0,1\}^A$ and $T\subseteq \{0,1\}^B$.
A \emph{balanced rectangle} is a rectangle with respect to a balanced partition.

For a Boolean function $f:\{0,1\}^X\to \{0,1\}$, a fixed partition $(A,B)$ of $X$, and a bit $b\in \{0,1\}$, the \emph{fixed-partition rectangle $b$-cover number of $f$}, denoted $\text{Cov}_{b}^{(A,B)}(f)$, is the least $k$ such that there exist rectangles $R_1,\ldots,R_k$ with respect to the partition $(A,B)$ satisfying
\(
f^{-1}(b)=\bigcup_{i=1}^kR_i.
\)
For a Boolean function $f:\{0,1\}^X\to \{0,1\}$ with $|X| \geq 2$ and a bit $b\in \{0,1\}$, the \emph{multi-partition rectangle $b$-cover number of $f$}, denoted $\text{Cov}_{b}^{\text{m}}(f)$, is the least $k$ such that there exist rectangles $R_1,\ldots,R_k$, each respecting a (possibly different) balanced partition, satisfying
\(
f^{-1}(b)=\bigcup_{i=1}^kR_i.
\)

\citep{bova2016knowledge} established the following fundamental relationship between the DNNF size of a function and its multi-partition rectangle $1$-cover number.

\begin{theorem}[\citep{bova2016knowledge}]\label{thm:bcms}
For every Boolean function $f:\{0,1\}^X\to\{0,1\}$ with $|X| \geq 2$, every DNNF computing $f$ has at least $\text{Cov}_1^{\text{m}}(f)$ gates.
\end{theorem}

\subsection{Graphs}

In this work, all graphs are undirected and simple (having no self-loops or parallel edges).
A graph is $d$-regular if every vertex has degree exactly $d$.
A graph $G=(V,E)$ is $k$-edge-colorable if there exists a function $c:E\to \{1,2,\ldots,k\}$ such that for every vertex $v \in V$, the edges incident on $v$ are colored with distinct colors.
For a graph $G=(V,E)$ and a set $S \subseteq V$, the subgraph of $G$ induced by $S$ is the graph $G[S]=(S,E[S])$ where $E[S]=\{e\in E: e\subseteq S\}$ is the set of edges of $G$ with both endpoints in $S$.

\subsection{Read-once branching programs}

We recall definitions of read-once branching programs (also called free binary decision diagrams) that are used in our proofs and also appear in \Cref{sec:applications}.

\begin{definition}[Nondeterministic FBDD]
A \emph{nondeterministic FBDD} (nFBDD) over a set of variables $X$ is a directed acyclic graph (DAG) with a distinguished source called the \emph{starting vertex}, and sinks labeled $1$ and $0$.
Each internal vertex either (i) is labeled by a variable $x\in X$ and has two outgoing edges labeled $0$ and $1$, or (ii) is labeled by $\lor$ and has two unlabeled outgoing edges.
On any source-to-sink path, each variable labels at most one vertex.
On an input $x\in \{0,1\}^X$, the computation begins at the starting vertex and then repeatedly does the following: if the current vertex is labeled by a variable, traverse the outgoing edge labeled with the value assigned to that variable by $x$; if the current vertex is labeled by a $\lor$, guess an outgoing edge to traverse and traverse it.
The computation accepts if there is some sequence of guesses that lead to the $1$-terminal, and otherwise it rejects.
The \emph{size} of an nFBDD is its number of vertices.
An nFBDD is \emph{complete} if every variable appears on every source-to-sink path.

A \emph{nondeterministic OBDD} is an nFBDD such that on every source-to-sink path variables appear in the same order.
An \emph{unambiguous FBDD} (uFBDD) is an nFBDD in which there is at most one sequence of guesses that lead to a $1$-terminal on any input.
Unambiguous OBDDs (uOBDDs) are defined analogously.

An \emph{FBDD} is an nFBDD without any nondeterministic vertices.
An \emph{OBDD} is an nOBDD without any nondeterministic vertices.
\end{definition}

We say that an FBDD and a DNNF are equivalent if they compute the same function.
The following is well known (see, e.g., \citep{amarilli2020connecting}).

\begin{fact}\label{fact:branching-to-dnnf}
For every nFBDD (respectively uFBDD) there is an equivalent DNNF (respectively d-DNNF) of size at most a constant factor greater.
For every nOBDD (respectively uOBDD) there is an equivalent structured DNNF (respectively structured d-DNNF) of size at most a constant factor greater.
\end{fact}

\section{An Appetizer: A Simple Conditional Lower Bound}\label{sec:conditional-lower-bound}

A long-standing open problem is whether there is a polynomial-time algorithm that takes a d-DNNF and constructs a d-DNNF computing its negation \citep{DM02}.
We give a negative answer to this question under the assumption $\NP\ne\RP$.
Our main result \Cref{thm:main-exp} already rules out the existence of such an algorithm, unconditionally, by proving an exponential lower bound on the size of the output for some input.
We include this conditional result here because its proof is much simpler.
Assuming the existence of a polynomial-time algorithm that compiles the negation of a d-DNNF into a d-DNNF, we show that 3-CNF-SAT reduces to the complement of polynomial identity testing (PIT) in deterministic polynomial time.

All polynomials considered in this section are defined over $\mathbb{Q}$.
For an NNF $E$, define its \emph{arithmetization} $P_E$ by replacing $\lor$-gates by addition, $\land$-gates by multiplication, and each negative literal $\neg x_i$ by $1-x_i$.
Constants $0$ and $1$, which may occur when simplifying circuits, are left unchanged.
Observe that $P_E$ has integer coefficients and is nonnegative on Boolean assignments.
Moreover, if $E$ is decomposable, then $P_E$ is multilinear, and if $E$ is deterministic, then $P_E$ agrees with $E$ on Boolean assignments.
PIT asks whether the polynomial computed by an arithmetic circuit is identically zero.
We use the
standard fact that the complement of PIT belongs to $\RP$.

We assume that an algorithm for negating d-DNNFs produces an output circuit with exactly the same variables as the input circuit.
This is without loss of generality.
Any additional output variables can be fixed to $0$, since the negation of the input function does not depend on them.
After removing these extra variables, we can reintroduce any missing input variable $x$ by conjoining the tautology $(x\lor\neg x)$.
These modifications preserve equivalence, determinism, and decomposability, and can be performed in polynomial time.

\begin{theorem}\label{thm:conditional-lower-bound}
There is no polynomial-time algorithm that, given a d-DNNF computing a Boolean function $f$, constructs a d-DNNF computing $\neg f$, unless $\NP=\RP$.
\end{theorem}

\begin{proof}
Assume that $\mathcal{A}$ is a polynomial-time algorithm that, given a d-DNNF $D$, produces a d-DNNF equivalent to $\neg D$.
Let $p(s)$ be a polynomial that bounds the running time of $\mathcal{A}$ on d-DNNFs of size $s$.
Under this hypothesis, we give a deterministic polynomial-time reduction from 3-CNF-SAT to the complement of PIT.

Let $\varphi=C_1\land\cdots\land C_n$ be a formula in 3-CNF, where $n\geq 1$ and $C_i=(\ell_{i,1}\lor\ell_{i,2}\lor\ell_{i,3})$ for every $i\in[n]$.
Let $y_{i,j}$ be a fresh variable for each $i\in[n]$ and $j\in[3]$.
Write $\operatorname{var}(\varphi)$ for the set of variables occurring in $\varphi$, and for each $x\in\operatorname{var}(\varphi)$, let $\operatorname{occ}(x)=\{y_{i,j}\mid \ell_{i,j}=x\text{ or }\ell_{i,j}=\neg x\}$.
Finally, let $t_{i,j}=y_{i,j}$ if $\ell_{i,j}$ is positive, and $t_{i,j}=\neg y_{i,j}$ otherwise.
Define
\begin{align*}
\alpha &= \bigwedge_{i=1}^n
\left(t_{i,1}\lor(\neg t_{i,1}\land t_{i,2})\lor(\neg t_{i,1}\land\neg t_{i,2}\land t_{i,3})\right),\\
\beta &= \bigwedge_{x\in\operatorname{var}(\varphi)}
\left(\bigwedge_{y\in\operatorname{occ}(x)}y\ \lor\ \bigwedge_{y\in\operatorname{occ}(x)}\neg y\right).
\end{align*}
We regard $\alpha$ and $\beta$ as circuits, simplifying double negations and implementing conjunctions and disjunctions with binary gates.
Both are d-DNNFs of size $O(n)$: their conjunctions are decomposable, and their disjunctions are deterministic by construction.
The circuit $\alpha$ encodes $\varphi$ using a separate variable for each literal occurrence, while $\beta$ enforces consistency among copies of the same variable.
Thus, $\alpha\land\beta$ is satisfiable if and only if $\varphi$ is satisfiable.

Now define the circuit $\gamma=\alpha\lor\beta$.
The only gate whose determinism is not guaranteed by construction is the disjunction $\alpha\lor\beta$.
Consequently, $\gamma$ is a d-DNNF if and only if $\varphi$ is unsatisfiable.
Using $\mathcal{A}$, the reduction constructs an arithmetic circuit as follows.
Run $\mathcal{A}(\gamma)$ for at most $p(|\gamma|)$ steps.
If it returns a DNNF $\delta$ with the same set of variables as $\gamma$ within this time, propagate constants in $\delta$, $\alpha$, and $\beta$, and construct the arithmetic circuit for $Q=P_\delta+P_\alpha+P_\beta-1$.
In all other cases, take $Q=1$ and use the constant circuit.
Whether the returned circuit is a DNNF with the required set of variables can be checked syntactically in polynomial time; we do not check whether it is deterministic.
The reduction outputs the resulting arithmetic circuit as its instance of the complement of PIT.
This construction runs in polynomial time.
In every case, the output circuit has polynomial size and computes a multilinear polynomial of degree at most $3n$.

To prove correctness, we show that
\[
\varphi\text{ is satisfiable}\quad\Longleftrightarrow\quad Q\not\equiv 0.
\]
First, suppose that $\varphi$ is unsatisfiable.
Then $\gamma$ is a valid input for $\mathcal{A}$, which therefore returns a d-DNNF $\delta$ equivalent to $\neg\gamma$ within the time bound and with the required variables.
In particular, $P_\delta$ agrees with $\delta$ on Boolean assignments.
Since $\alpha$ and $\beta$ are mutually exclusive and $\delta$ computes $\neg(\alpha\lor\beta)$, we have $P_\delta(\bar a)+P_\alpha(\bar a)+P_\beta(\bar a)=1$ for every Boolean assignment $\bar a$.
Thus $Q$ vanishes on all Boolean assignments.
Moreover, $Q$ is multilinear because $P_\delta$, $P_\alpha$, and $P_\beta$ are multilinear.
A multilinear polynomial is uniquely determined by its values on the Boolean cube, so $Q\equiv 0$.
Second, suppose that $\varphi$ is satisfiable.
Since $\gamma$ is not deterministic, $\mathcal{A}$ may behave arbitrarily.
If the reduction takes $Q=1$, then $Q\not\equiv 0$.
Otherwise, take a Boolean assignment $\bar a$ satisfying both $\alpha$ and $\beta$.
Since $P_\delta(\bar a)\geq 0$, we have $Q(\bar a)=P_\delta(\bar a)+1\geq 1$, so again~$Q\not\equiv 0$.

This proves that, assuming $\mathcal{A}$ exists, 3-CNF-SAT reduces to the complement of PIT in deterministic polynomial time.
Since the complement of PIT belongs to $\RP$, we obtain an $\RP$ algorithm for 3-CNF-SAT and conclude that $\NP=\RP$.
\end{proof}

\section{Exponential Separation}\label{sec:exponential-separation}

In this section, we give simple functions with linear d-DNNF size whose negation requires exponential d-DNNF size.

\subsection{Function definition and upper bound}\label{sec:defining-the-function}

Fix a $3$-regular and $3$-edge-colorable graph $G=(V,E)$ on vertices $V=[n]$, and fix a proper $3$-edge-coloring $c:E\to \{1,2,3\}$ of $G$.
We now define a Boolean function $f_G:\{0,1\}^{[n]}\to \{0,1\}$.
Assignments $x\in \{0,1\}^{[n]}$ are identified with subsets $S\subseteq V=[n]$ such that $i\in S$ iff $x(i)=1$.
For $x\in \{0,1\}^{[n]}$, let $G_x$ be the subgraph of $G$ induced by $x$.
We say $G_x$ contains a color $c$ if it contains an edge of color $c$.
Define $f_G(x)=1$ if and only if $G_x$ contains at least one edge and at most two colors.
Thus $\lnot f_G(x)=1$ if and only if $x$ is an independent set in $G$ or $G_x$ contains all three colors.

It is easy to show a linear upper bound on the d-DNNF size of $f_G$.

\begin{proposition}\label{prop:upper-bound}
The d-DNNF size of $f_G$ is $\Theta(n)$.
\end{proposition}

\begin{proof}
Observe that $f_G(x)=1$ if and only if
\begin{align*}
&\text{$G_x$ contains color $1$ but not color $2$, or}\\
&\text{$G_x$ contains color $2$ but not color $3$, or}\\
&\text{$G_x$ contains color $3$ but not color $1$.}
\end{align*}
Indeed, if $G_x$ satisfies any of these conditions, then $G_x$ contains some edge (and so some color) but at most two colors, so $f_G(x)=1$.
Conversely, if $f_G(x)=1$, then it is easy to check by cases that $G_x$ satisfies one of these conditions.
Observe that the three conditions are mutually exclusive.

It now suffices to show that each condition is computable by a linear size OBDD.
If so, each condition is also computable by a linear size d-DNNF by \Cref{fact:branching-to-dnnf}.
The disjunction of these three mutually exclusive d-DNNFs
may be formed by adding two additional deterministic $\lor$ gates.
We now construct small OBDDs for each condition.

Consider the condition that $G_x$ contains color $c$ but not $c'$.
Consider the graph obtained by removing all edges of the third color from $G$.
Since $G$ is $3$-regular, the resulting graph is $2$-regular.
Thus, it is a disjoint union of cycles. In order to visit every edge of color $c$ or $c'$, we read the cycles one at a time in any order.
For each cycle, read the vertices of the cycle in order (in either direction) remembering the value of the first vertex, the value of the previous vertex, and whether an edge of color $c$ has yet been found.
If ever an edge with color $c'$ is found, go immediately to a $0$-terminal.
If all vertices have been read and $c$ has been seen, go to a $1$-terminal; otherwise, go to a $0$-terminal.
Since the cycles are disjoint, each vertex is read exactly once.
Only three bits of memory are needed, and so the OBDD size is at most $8n=O(n)$.

Finally, the matching lower bound follows from the fact that any function depending on $n$ variables has d-DNNF size $\Omega(n)$.
\end{proof}

We remark that taking the graph to be $3$-regular
is crucial. While the lower bounds proved in the next section also hold for $d$-regular graphs for constant $d\ge 3$, we do not know whether the d-DNNF size is small when $d>3$.
In particular, the above argument does not generalize to $d>3$ since there is no clear way to rewrite the function as a disjunction of some easily computable mutually exclusive events.

\subsection{Exponential lower bound}\label{sec:lower-bound}

We now show that the DNNF size of $\lnot f_G$ is large if $G$ is an edge expander.
Actually, we only require expansion across balanced cuts.
For a constant $\gamma\in (0,1)$, we say that a graph $G=(V,E)$ is a \emph{balanced-cut $\gamma$-edge expander}
if for any cut $(A,B)$ of $V$ with $|A|,|B|\ge |V|/3$ there are at least $\gamma|V|$ edges crossing the partition.
In total, we require that $G$ be a simple $3$-regular $3$-edge-colorable balanced-cut edge expander.
The existence of such graphs may be easily established (e.g., \citep[Theorem 2.9]{goldreich2011randomized}), and explicit constructions are also known \citep{alon2021explicit,cs2024conditional}.

\begin{proposition}\label{prop:suitable-expanders}
There is an absolute constant $\gamma\in (0,1)$ and a deterministic polynomial-time algorithm $A$ such that, for all even $n\ge 6$, on input $1^n$, $A$ outputs a simple $3$-regular balanced-cut $\gamma$-edge expander $G=(V,E)$ with $|V|=n$ together with a proper $3$-edge-coloring of $G$.
\end{proposition}

For completeness, we give a proof of \Cref{prop:suitable-expanders} in \Cref{app:expanders}, which follows easily from known constructions.
For the remainder of this section, we fix a graph $G=(V,E)$ with $|V|=n$ as promised by \Cref{prop:suitable-expanders} and a proper $3$-edge-coloring of $G$, and we define $f_G$ as above.

The remainder of this section is devoted to proving the following central theorem.

\begin{theorem}\label{lem:exp-lower-bound}
$\text{Cov}_0^{\text{m}}( f_G) = 2^{\Theta(n)}$. Therefore, the smallest DNNF computing $\lnot f_G$ has $2^{\Theta(n)}$ gates.
\end{theorem}

Note that the second part follows from the first by \Cref{thm:bcms}, and so we now prove the first part.
To prove the $\text{Cov}_0^{\text{m}}(f_G)$ lower bound, we use the \emph{rectangle size technique}.
Namely, we put a probability distribution $\mu$ on $f_G^{-1}(0)$ and then argue that for any balanced rectangle $R\subseteq f_G^{-1}(0)$ and assignment $X\in \{0,1\}^n$ sampled from $\mu$, we have $\mathbb{P}\left[X\in R\right]\le 2^{-\Omega(n)}$.
Here we have abused notation (and will continue to) by writing $X\in R$ when we mean $(X|_A,X|_B)\in R$ where $(A,B)$ is the balanced partition that $R$ respects, and $X|_C$ is the restriction of $X$ to $C$.
For us, $\mu$ will be the uniform distribution on assignments $X$ corresponding to independent sets in $G$.
To establish the rectangle size bound, we proceed with three lemmas.

For an edge $e=\{u,v\}$, let the \emph{neighborhood of $e$}, denoted $N(e)$, be the set of vertices containing $u$ and $v$ and any neighbor of $u$ or $v$.
For a partition $(A,B)$ of $V$, we say an edge $e=\{u,v\}$ is a \emph{crossing edge} if $u\in A$ and $v\in B$.
\begin{lemma}\label{lem:many-disjoint-crossers}
For any balanced partition $(A,B)$ of $V$, the graph $G$ has $\Omega(n)$ crossing edges of the same color whose neighborhoods are pairwise disjoint.
\end{lemma}

\begin{proof}
By balanced-cut edge expansion, $G$ has at least $\gamma n$ crossing edges.
By averaging, at least $\gamma n / 3$ of them have the same color.
Greedily select and discard one such edge $e$, and discard any other $e'$ such that $N(e)\cap N(e')\neq \emptyset$.
Repeat until no edges remain.
Clearly the selected edges have pairwise disjoint neighborhoods; we now show that there are $\Omega(n)$ of them.
Consider a step where $e$ is selected.
If $N(e)\cap N(e')\neq \emptyset$ for some unselected edge $e'$, then some endpoint of $e'$ is at distance at most $2$ from some endpoint of $e$.
Since the graph is $3$-regular, there are at most constantly many such edges $e'$, and so constantly many edges are discarded in each step.
Thus $\Omega(n)$ edges are selected.
\end{proof}

We remark that balanced-cut edge expansion is used only to prove \Cref{lem:many-disjoint-crossers}.

Now let $X\in \{0,1\}^n$ be the indicator vector of a uniformly random independent set in $G$,
and fix a balanced rectangle $R\subseteq f_G^{-1}(0)$, respecting some partition $(A,B)$.
The next two lemmas establish that $\mathbb{P}\left[X\in R\right]\le 2^{-\Omega(n)}$.

With respect to the balanced partition $(A,B)$, fix $k=\Omega(n)$ distinct crossing edges $e_1,\ldots,e_k$
of the same color and with pairwise disjoint neighborhoods, as promised by \Cref{lem:many-disjoint-crossers}.
Let $Z=V\backslash \left(\cup_{i\in [k]}e_i\right)$ be the set of vertices not incident to any of these edges.
For an assignment $z\in \{0,1\}^Z$, call an edge $e_i$ \emph{free with respect to $z$}
if $z(t)=0$ for all $t\in N(e_i)\backslash e_i$.
Let \[\text{free}(z)=\{i\in [k]\mid \text{$e_i$ is free with respect to $z$}\}.\]

\begin{lemma}\label{lem:exp-small-frac-in-r(J)}
For every possible value $z$ of $X_Z$,
we have $\mathbb{P}\left[X \in R \mid X_Z=z\right] \leq \left(\frac{2}{3}\right)^{\#\text{free}(z)}$.
\end{lemma}

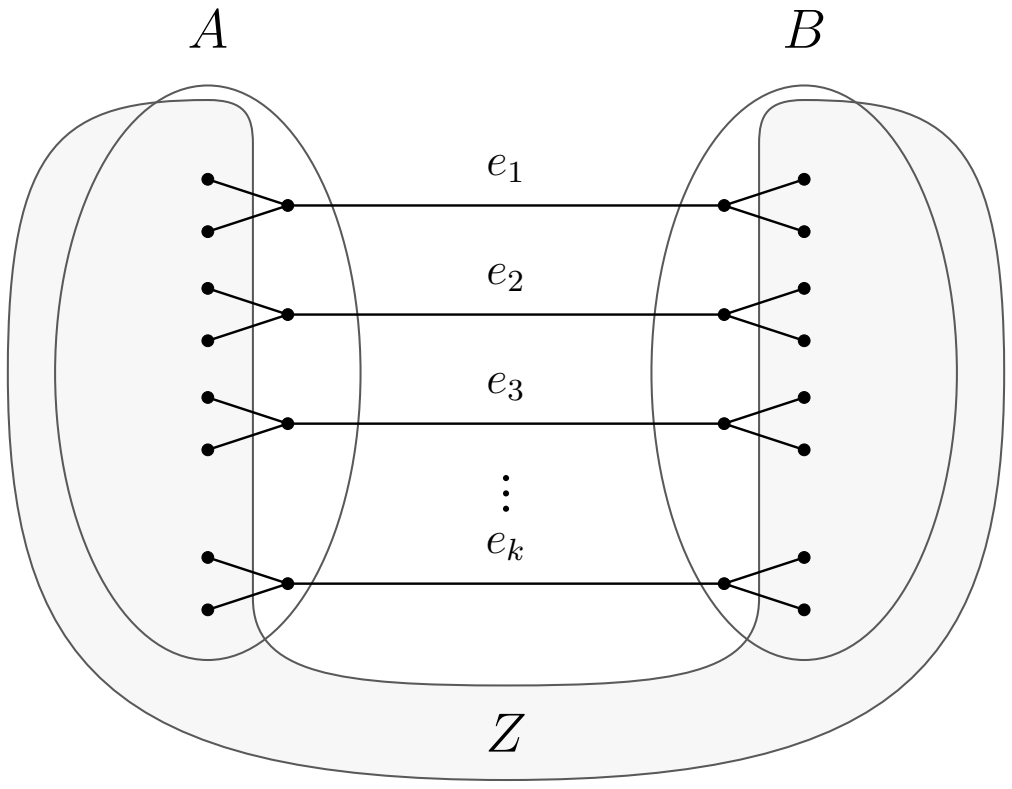
\begin{figure}
\centering
\resizebox{0.4\textwidth}{!}{%
\begin{tikzpicture}[
  x=1cm,y=1cm,
  line cap=round,line join=round,
  region/.style={draw=black!65,line width=.8pt},
  edge/.style={draw=black,line width=.95pt},
  vertex/.style={circle,fill=black,draw=black,inner sep=0pt,
                 minimum size=4.6pt},
  edge label/.style={above=3pt,font=\large,scale=1.5},
  set label/.style={font=\Large,scale=1.5}
]

\path[region,fill=black!3]
  (-3.48,3.50)
  .. controls (-3.48,3.90) and (-3.60,4.10) .. (-4.10,4.10)
  .. controls (-6.10,4.10) and (-6.85,3.55) .. (-6.85,.35)
  .. controls (-6.85,-3.60) and (-5.50,-5.25) .. (0,-5.25)
  .. controls (5.50,-5.25) and (6.85,-3.60) .. (6.85,.35)
  .. controls (6.85,3.55) and (6.10,4.10) .. (4.10,4.10)
  .. controls (3.60,4.10) and (3.48,3.90) .. (3.48,3.50)
  -- (3.48,-2.75)
  .. controls (3.48,-3.80) and (2.30,-3.95) .. (0,-3.95)
  .. controls (-2.30,-3.95) and (-3.48,-3.80) .. (-3.48,-2.75)
  -- cycle;

\draw[region] (-4.10,.35) ellipse [x radius=2.10,y radius=3.95];
\draw[region] ( 4.10,.35) ellipse [x radius=2.10,y radius=3.95];
\node[set label,above=6pt] at (-4.10,4.30) {$A$};
\node[set label,above=6pt] at ( 4.10,4.30) {$B$};
\node[set label] at (0,-4.60) {$Z$};

\foreach \i/\y in {1/2.65,2/1.15,3/-.35,k/-2.55} {
  \coordinate (L\i) at (-3.00,\y);
  \coordinate (R\i) at ( 3.00,\y);

  \foreach \d in {-1,1} {
    \draw[edge] (L\i) -- (-4.10,{\y+.36*\d});
    \draw[edge] (R\i) -- ( 4.10,{\y+.36*\d});
    \node[vertex] at (-4.10,{\y+.36*\d}) {};
    \node[vertex] at ( 4.10,{\y+.36*\d}) {};
  }

  \draw[edge] (L\i) -- node[edge label] {$e_{\i}$} (R\i);
  \node[vertex] at (L\i) {};
  \node[vertex] at (R\i) {};
}
\node[font=\Large,scale=1.5] at (0,-1.15) {$\vdots$};

\end{tikzpicture}%
}
\caption{The $X_{e_i}$'s are independent conditioned on $X_Z=z$. (Note that the picture is an idealization; e.g., the neighbors of the $A$-endpoint of $e_1$ need not also reside in $A$.)}\label{fig:exp-diagram}
\end{figure}

\begin{proof}

Fix an independent set $z\in \{0,1\}^Z$.
Consider the distribution of $X_{e_i}$
conditioned on $X_Z=z$: see \Cref{fig:exp-diagram} for a picture.
All neighbors in $N(e_i)\backslash e_i$ are already fixed, and so the distribution of $X_{e_i}$ is independent of that of the other $X_{e_j}$'s for $j\neq i$.
Moreover, since $X$ is (an indicator for) a uniformly random independent set, we have for all free edges $e_i$, the distribution of $X_{e_i}$ is uniform on the three assignments $(0,0)$, $(0,1)$, and $(1,0)$
(the assignment $(1,1)$ has probability zero since it cannot be part of an independent set).

Say an assignment $x\in \{0,1\}^V$ is consistent with $z$ if $x(t)=z(t)$ for all $t\in Z$.

\noindent\textbf{Claim.}
For each free edge $e_i=\{u_i,v_i\}$, there is an endpoint $w_i\in e_i$
such that $x(w_i)=0$ for every independent set $x\in R$ consistent with $z$.

\noindent \emph{Proof of Claim.}
Consider an edge $e_i=\{u_i,v_i\}$ with $u_i\in A$ and $v_i\in B$ that is free wrt $z$.
Suppose $x,x'$ are two independent sets in $R$ that are consistent with $z$
and such that $x(u_i)=1$ and $x'(v_i)=1$.
But now form $y$ by taking the $A$ part of $x$ and the $B$ part of $x'$.
Because $R$ is a rectangle, $y\in R$.
Clearly $y(u_i)=y(v_i)=1$, and so $G_y$ contains at least one edge $e_i$.
Also, since the $A$ part of $y$ is an independent set, and the $B$ part of $y$ is an independent set, and since $x$ and $x'$ differ only in the endpoints of the $e_i$'s, $G_y$ only contains edges among $e_1,\ldots,e_k$.
So $G_y$ contains exactly one color, and $y\notin f_G^{-1}(0)$, contradicting $R\subseteq f_G^{-1}(0)$.\qed

We now use the claim to finish the proof of the lemma.
For each free edge $e_i$ let $w_i$ be the endpoint of $e_i$ promised by the claim (i.e., such that $w_i$ is fixed to zero by $R$ in all independent sets consistent with $z$).
Then we have:
\begin{align*}
\mathbb{P}\left[X\in R\mid X_Z=z\right]
&\le \mathbb{P}\left[\wedge_{i\in \text{free}(z)}X_{w_i}=0 \mid X_Z=z\right] && \\
&= \prod_{i\in \text{free}(z)}\mathbb{P}\left[X_{w_i}=0 \mid X_Z=z\right] && \text{(conditional independence)}\\
&\le \left(\frac{2}{3}\right)^{\#\text{free}(z)} && \text{(uniformity)}\qedhere
\end{align*}

\end{proof}

We now establish $\mathbb{P}\left[X \in R\right] \leq 2^{-\Omega(n)}$ by
using the previous lemma and showing that $\#\text{free}(X_Z)$ is large (meaning $\Omega(n)$) with overwhelming probability.
This uses the Chernoff bound whose statement is given in \Cref{app:chernoff}.
We'd like to apply a Chernoff bound directly on the indicators for the events ``edge $e_i$ is free'', but we cannot since these are dependent events.
Instead, we find related variables that are independent and whose sum is stochastically dominated by the sum of our indicators.

\begin{lemma}\label{lem:exp-small-frac-overall}
$\mathbb{P}\left[X \in R\right] \leq 2^{-\Omega(n)}$.
\end{lemma}

\begin{proof}
Let $Y_i$ be the indicator random variable for the event that $e_i$ is free.
Let $D_i=N(e_i)\backslash e_i$.
We will now establish that

\begin{align}
&\mathbb{P}\left[Y_i=1\mid Y_1=y_1,\ldots,Y_{i-1}=y_{i-1}\right] \nonumber \\
&\quad =\sum_a
\mathbb{P}\left[Y_i=1\mid X_{V\setminus D_i}=a\right]
\cdot
\mathbb{P}\left[X_{V\setminus D_i}=a
\mid Y_1=y_1,\ldots,Y_{i-1}=y_{i-1}\right]
\label{eq:total-prob} \\
&\quad \ge \frac{1}{16}. \nonumber
\end{align}

The first step is justified by the law of total probability,
where the sum is over all values of $a$ that are taken with positive probability.
The second step is justified as follows.
In \Cref{eq:total-prob}, consider $\mathbb{P}\left[Y_i=1\mid X_{V\setminus D_i}=a\right]$.
Conditioned on all vertices outside $D_i$, at most $2^4=16$ possible values of $X_{D_i}$ remain,
and at least one of them (the all-zero assignment, corresponding to the empty set) corresponds to a valid independent set.
Each value corresponding to an independent set is equally likely, and thus each such conditional probability is at least $1/16$.
The whole expression is a convex combination of values each at least $1/16$, and so is itself at least $1/16$.

The $Y_i$'s are not independent, but one may sample $Y_1,\ldots,Y_k$ in order by setting $Y_i=1$ with probability $\mathbb{P}\left[Y_i=1\mid Y_1=y_1,\ldots,Y_{i-1}=y_{i-1}\right]\ge 1/16$.
Thus if one were to instead sample independent coins $C_1,\ldots,C_k$ with probability $\mathbb{P}\left[C_i=1\right]=1/16$,
one would guarantee that, for any threshold $t$:
\[
\mathbb{P}\left[\sum_{i=1}^k Y_i \ge t\right] \ge \mathbb{P}\left[\sum_{i=1}^k C_i \ge t\right].
\]
That is, $\sum_{i=1}^k Y_i$ stochastically dominates $\sum_{i=1}^k C_i$.
Therefore, by the Chernoff bound,
\[
\mathbb{P}\left[\sum_{i=1}^k Y_i < k/32\right]\le \mathbb{P}\left[\sum_{i=1}^k C_i < k/32\right]\le e^{-k/128}\le 2^{-\Omega(n)}.
\]
Finally,
\begin{align*}
\mathbb{P}\left[X\in R\right]
&=\mathbb{P}\left[\#\text{free}(X_Z)<k/32\right]
\cdot \mathbb{P}\left[X\in R\mid \#\text{free}(X_Z)<k/32\right]\\
&\quad + \mathbb{P}\left[\#\text{free}(X_Z)\ge k/32\right]
\cdot \mathbb{P}\left[X\in R\mid \#\text{free}(X_Z)\ge k/32\right]\\
&\le 2^{-\Omega(n)}\cdot 1 + 1\cdot 2^{-\Omega(n)}\\
&\le 2^{-\Omega(n)}.\qedhere
\end{align*}
\end{proof}

We now prove \Cref{lem:exp-lower-bound} from
\Cref{lem:exp-small-frac-overall} using the rectangle size technique.

\begin{proof}[Proof of \Cref{lem:exp-lower-bound}]
Let $I$ be the set of all $x\in \{0,1\}^n$ indicating independent sets in $G$.
By \Cref{lem:exp-small-frac-overall}, for any balanced rectangle $R\subseteq f_G^{-1}(0)$,
\[
\mathbb{P}\left[X \in R\right]= \frac{|R\cap I|}{|I|} \leq 2^{-\Omega(n)}.
\]
Suppose $R_1,\ldots,R_t$ are balanced rectangles
such that $\bigcup_{i\in [t]}R_i=f_G^{-1}(0)$.
Then,
\[
|I|\le \sum_{i=1}^t|R_i\cap I|\le t|I|2^{-\Omega(n)}.
\]
Thus, $t\ge 2^{\Omega(n)}$.

The upper bounds in \Cref{lem:exp-lower-bound} are universal upper bounds.
Any function has a DNF of size $2^{O(n)}$.
Convert it to a DNNF by the standard transformation of
unbounded fan-in $\lor$'s and $\land$'s with fan-in two $\lor$'s and $\land$'s.
\end{proof}

\section{Quasipolynomial Separation with a Structured Input}\label{sec:quasipolynomial-sep}

In this section we give an alternative and incomparable answer to the question of whether
d-DNNF is polynomially closed under negation.
In particular, we prove \Cref{thm:main-quasi}
which exhibits a function $f$ such that the structured d-DNNF
size is small, but even the DNNF size of $\lnot f$ is
quasipolynomially larger.
This also answers the central question whether d-DNNF is polynomially closed under negation, since any structured d-DNNF is also a d-DNNF.
\Cref{thm:main-quasi} may be viewed as a strengthening of the main result of \citet{vinall2024structured};
it strengthens the lower bound on $\lnot f$ to hold against general DNNF
(rather than only structured DNNF),
and it quantitatively improves the separation
by removing logarithmic factors in the exponent.
The proof proceeds similarly to that in \citet{vinall2024structured};
we take a known function from the literature on query to communication lifting,
and then we apply a further lifting theorem to obtain the desired separation.
The improvement to DNNF comes from a novel lifting theorem which lifts all the way
to multi-partition complexity (rather than best-partition complexity).
The quantitative improvement comes from applying the lift to an
input DNF which itself has stronger properties, and has only been recently
constructed \citep{pabbaraju2026optimal}.

While the gap in \Cref{thm:main-quasi} is quasipolynomial rather than exponential,
\Cref{thm:main-quasi} has a different strength over \Cref{thm:main-exp}, namely
that the function $f$ even has small uOBDDs (and structured d-DNNFs).
This fact will later be crucial in applications to automata-theoretic problems.

To prove \Cref{thm:main-quasi}, we first prove a general lifting theorem in \Cref{sec:lift} which
transforms functions with a large fixed-partition cover number
into functions with a large multi-partition cover number.
Then in \Cref{sec:apply-lift} we apply the lift to known functions with
sufficient properties to obtain \Cref{thm:main-quasi}.

\subsection{A multi-partition lifting theorem}\label{sec:lift}

For a matrix $E\in \mathbb{F}^{n\times N}$ and a set $A\subseteq [N]$, we denote by $E_A$ the submatrix of $E$ consisting of the columns indexed by $A$.
For a vector $v\in \mathbb{F}^N$ and a set $A\subseteq [N]$, we denote by $v_A$ the subvector of $v$ consisting of the entries indexed by $A$.
In this section we prove the following theorem.

\begin{theorem}[Multi-Partition Lifting Theorem]\label{thm:lift}
Let $n\in \mathbb{N}$ be sufficiently large.
There exists a full rank matrix $E\in \mathbb{F}_2^{n\times N}$ with $N=O(n)$ satisfying the following.
For every Boolean function $f:\mathbb{F}_2^n\to\{0,1\}$, any partition $(P,Q)$ of $[n]$, and any $b\in \{0,1\}$,
the function $F:\mathbb{F}_2^{N}\to\{0,1\}$ given by $F(x)=f(Ex)$ satisfies
\[
\text{Cov}_b^{m}(F)\ge \frac{\text{Cov}_b^{P,Q}(f)}{64n}.
\]
\end{theorem}

To prove \Cref{thm:lift}, we first require a basic fact from linear
algebra and a lemma about the existence of certain high rank matrices.

\begin{fact}\label{fact:preimage-count}
Let $E\in \mathbb{F}_2^{n\times N}$ with $\operatorname{rank} E= k$ and $z\in \operatorname{im} E$.
Then there are exactly $2^{N-k}$ values $x\in \mathbb{F}_2^N$ such that $z=Ex$.
\end{fact}

We now prove the following lemma.

\begin{lemma}\label{lem:existence-of-E}
There is a deterministic polynomial time algorithm which, on input
$1^n$ for any sufficiently large $n$, outputs a full rank matrix
$E\in\mathbb{F}_2^{n\times N}$ with $N=O(n)$ such that for any
$A\subseteq[N]$ with $|A|\ge N/3$, $\operatorname{rank} E_A\ge n-3$.
\end{lemma}

The existence of matrices of the sort in \Cref{lem:existence-of-E} may
be easily established via the probabilistic method using a union bound.
To obtain the explicit matrices promised by \Cref{lem:existence-of-E},
we use a connection to coding theory.
\Cref{lem:existence-of-E} is proved in \Cref{app:suitable-matrices}.

Using \Cref{fact:preimage-count} and \Cref{lem:existence-of-E} we now prove \Cref{thm:lift}.

\begin{proof}[Proof of \Cref{thm:lift}]
Let $E\in\mathbb{F}_2^{n\times N}$, with $N=O(n)$, be as promised by \Cref{lem:existence-of-E}.
Fix a partition $(P,Q)$ of $[n]$ and some $b\in \{0,1\}$.
Suppose $R_1,\ldots,R_t$ are rectangles with respect to balanced partitions such that $\cup_{i=1}^tR_i=F^{-1}(b)$.
Assume $|f^{-1}(b)|\ge 1$ and so $t\ge 1$, else the theorem is trivial.
We first show that it suffices to prove the following claim.

\noindent {Claim:} For any $Z \subseteq f^{-1}(b)$, there is a rectangle $R'\subseteq f^{-1}(b)$ with respect to $(P,Q)$ such that $|R'\cap Z|\ge |Z|/(64t)$.

Assuming the claim, we construct a rectangle cover of $f^{-1}(b)$ greedily.
Begin with $Z=f^{-1}(b)$ and repeatedly choose a rectangle as in the claim, removing the points of $R'\cap Z$ from $Z$ each time.
After $64nt$ steps, the number of remaining elements is (using $1+x\le e^x$) at most
\[
|f^{-1}(b)|\left(1-\frac{1}{64t}\right)^{64nt}\le 2^ne^{-n}=\left(\frac{2}{e}\right)^n<1.
\]
Thus $\text{Cov}_b^{P,Q}(f)\le 64nt$.

We now prove the claim.
Let $Z \subseteq f^{-1}(b)$.
Because $E$ is full rank (applying \Cref{fact:preimage-count}), there are at least $2^{N-n}|Z|$ preimages in $E^{-1}(Z)$.
By averaging, some $R\in \{R_1,\ldots,R_t\}$ contains at least $2^{N-n}|Z|/t$ of the preimages in $E^{-1}(Z)$.
Write $R=S\times T$ for $S\subseteq \mathbb{F}_2^{A}$ and $T\subseteq \mathbb{F}_2^{B}$ where $(A,B)$ is a balanced partition of $[N]$.

Identify $p\in \mathbb{F}_2^P$ and $q\in \mathbb{F}_2^Q$ with the elements $p,q\in \mathbb{F}_2^n$ obtained by filling in missing entries by zeros.
Thus every $z\in \mathbb{F}_2^n$ has a unique representation $z=p+q$ with $(p,q)\in \mathbb{F}_2^P\times\mathbb{F}_2^Q$.

For any $x\in R$, let $z=Ex=E_Ax_A+E_Bx_B$.
We also have $z=p+q$ with $(p,q)\in \mathbb{F}_2^P\times\mathbb{F}_2^Q$.
Since $E_Ax_A+E_Bx_B=p+q$, let $w=E_Ax_A+p=E_Bx_B+q$.
So, $p=E_Ax_A+w$ and $q=E_Bx_B+w$.
Label each $x\in R$ with its $w\in \mathbb{F}_2^n$ in this way.
Since there are at most $2^n$ labels, some $w\in \mathbb{F}_2^n$ labels at least $2^{N-2n}|Z|/t$ of the preimages in $R\cap E^{-1}(Z)$.

Let
\[
R'_w=\{p\in \mathbb{F}_2^P \mid  p+w\in E_A(S)\}\times\{q\in \mathbb{F}_2^Q \mid  q+w \in E_B(T)\}.
\]
Observe that $R'_w$ is a rectangle with respect to $(P,Q)$.
Moreover, for any $z=p+q\in R'_w$, there is an $x\in R$ such that $E_Ax_A=p+w$ and $E_Bx_B=q+w$, and so $z=E_Ax_A+w+E_Bx_B+w=Ex$.
Since $R\subseteq F^{-1}(b)$, $f(Ex)=f(z)=b$.
Thus $R'_w\subseteq f^{-1}(b)$.

It remains to show $|R'_w\cap Z|$ is large.
By \Cref{fact:preimage-count} and the rank property of $E$ promised by \Cref{lem:existence-of-E}, for any $z=p+q\in f^{-1}(b)$, $p+w$ and $q+w$ have at most $2^{|A|-n+3}$ and $2^{|B|-n+3}$ preimages in $E^{-1}_A(p+w)$ and $E^{-1}_B(q+w)$ respectively.
Thus, $z$ has at most $2^{N-2n+6}$ preimages among the $x\in R$ labeled by $w$.
But each $x\in R\cap E^{-1}(Z)$ labeled by $w$ corresponds to some $z\in R'_w\cap Z$.
So,
\[
|R'_w\cap Z|\ge \frac{2^{N-2n}|Z|/t}{2^{N-2n+6}}=\frac{|Z|}{64t}.
\qedhere
\]

\end{proof}

\subsection{Applying the lift}\label{sec:apply-lift}

We now apply the lift (\Cref{thm:lift}) to known functions from
query and communication complexity theory in order
to prove \Cref{thm:main-quasi}.
Multiple functions
suffice to obtain a
quasipolynomial gap \citep{goos2015lower,bendavid2017low,balodis2021unambiguous,pabbaraju2026optimal}.
We focus on that of \citet{pabbaraju2026optimal} since it provides
the quantitatively optimal gap, though others are perhaps simpler.

A DNF is \emph{unambiguous} if its terms are
pairwise mutually exclusive (the top $\lor$-node is deterministic).
The \emph{width} of a DNF is the maximum number of literals in any one of its terms.

\begin{proposition}[{\citep[Theorem~2]{pabbaraju2026optimal}}]\label{prop:pabbaraju-input}
For every sufficiently large integer $k$, there is a Boolean function
$f_k:\{0,1\}^{n}\to\{0,1\}$, where $n=6k^2$, and a balanced partition
$(P,Q)$ of $[n]$ such that $f_k$ has an unambiguous DNF of width $O(k)$ and
\[
\text{Cov}_0^{(P,Q)}(f_k)\ge 2^{\Omega(k^2)}.
\]
\end{proposition}

Observe that a function computable by a uDNF of width $w$
is computable by a d-DNNF of size $2^{O(w)}$.

\begin{lemma}\label{lem:lift-upper-bound}
Let $f:\{0,1\}^n\to\{0,1\}$ be computable by an unambiguous DNF of width $w$.
Then for every integer $N\ge 1$ and every $E\in\mathbb{F}_2^{n\times N}$, the function $F(x)=f(Ex)$
is computable by a complete uOBDD of size $O(N2^{2w})$ with respect to any variable order.
\end{lemma}

\begin{proof}

Take some width-$w$ unambiguous DNF computing $f:\{0,1\}^n\to\{0,1\}$
with at most $2^w$ terms.
We refer to $Ex\in \{0,1\}^n$ as the inner variables and
to $x\in \{0,1\}^N$ as the outer variables.
Fix any variable order $x_{\pi(1)},\ldots,x_{\pi(N)}$ of the outer variables.

We first show how to compute a width-$w$ term in the inner variables
as a function of the outer variables,
using a complete uOBDD respecting $x_{\pi(1)},\ldots,x_{\pi(N)}$.
The term depends on at most $w$ of the inner variables,
each of the form $\langle E_i^\top, x\rangle$
where $E_i$ is the $i$th row of $E$ and $x\in \{0,1\}^N$.
To determine the value of all $w$ inner variables, simply read
the outer variables in their prescribed order, remembering the
$w$ relevant parities of the variables read so far (which
together take at most $2^w$ values).
In particular, after reading $x_{\pi(k)}$ remember
$\sum_{j\le k} E_{i,\pi(j)}x_{\pi(j)}$ over $\mathbb{F}_2$
for each of the $w$ relevant rows.
One thus obtains a complete OBDD respecting $x_{\pi(1)},\ldots,x_{\pi(N)}$
and computing any width-$w$ term of the inner variables
of size at most $O(N2^w)$.

In this way construct a size $O(N2^w)$ OBDD for every term in the DNF.
Use a binary tree of nondeterministic choices to select a term,
and then run its OBDD.
The nondeterministic choices are unambiguous since
the original DNF is unambiguous.
Its size is at most
$O\left(2^w\cdot N2^w+2^w\right)=O(N2^{2w}).$
\end{proof}

We remark that \Cref{lem:lift-upper-bound} may be straightforwardly generalized to show the same upper bound on the structured d-DNNF size of $F_k$ with respect to any vtree.

Consider the following theorem, an analogue to
\Cref{thm:main-quasi} but on a smaller set of variables.

\begin{theorem}\label{thm:quasi-unpadded}
For every sufficiently large integer $k$, there is a Boolean function
$F_k:\{0,1\}^{N}\to\{0,1\}$, where $N=\Theta(k^2)$, such that $F_k$ is computable by a structured d-DNNF of size $2^{O(k)}$,
but every DNNF computing $\lnot F_k$ has size $2^{\Omega(k^2)}$.
\end{theorem}

We first show that \Cref{thm:main-quasi} follows
from \Cref{thm:quasi-unpadded} by a simple padding argument.

\begin{proof}[Proof of \Cref{thm:main-quasi}]
Take $F_k:\{0,1\}^N\to\{0,1\}$ as in \Cref{thm:quasi-unpadded}, with $N=\Theta(k^2)$.
Fix a sufficiently large constant $A$ and let $n=\lceil 2^{Ak}\rceil$.
For $k$ large enough so that $N\le n$, define
\[
f(x_1,\ldots,x_n)=F_k(x_1,\ldots,x_N).
\]
By \Cref{lem:lift-upper-bound}, $F_k$ has a complete uOBDD of size $2^{O(k)}$ respecting the order $x_1,\ldots,x_N$.
Replace each of its two terminals by a chain that reads the added variables in order and ends at a terminal with the same label.
This gives a complete uOBDD for $f$ respecting the order $x_1,\ldots,x_n$, of size $2^{O(k)}+O(n)=O(n)$ by the choice of $A$.
By \Cref{fact:branching-to-dnnf}, $f$ therefore is computable by a structured d-DNNF of size $O(n)$.

Any DNNF computing $\neg f$ gives a DNNF computing $\neg F_k$ of no greater size by fixing the added variables to zero and simplifying constants.
Thus, by \Cref{thm:quasi-unpadded}, its size is at least
\[
2^{\Omega(k^2)}=n^{\Omega(\log n)},
\]
since $\log n=\Theta(k)$.
\end{proof}

We may now prove \Cref{thm:quasi-unpadded}.

\begin{proof}[Proof of \Cref{thm:quasi-unpadded}]
Let $f_k:\{0,1\}^{n}\to\{0,1\}$ and $(P,Q)$ be
as promised by \Cref{prop:pabbaraju-input}, with $n=6k^2$.
Apply \Cref{thm:lift} to obtain $E\in\mathbb{F}_2^{n\times N}$
with $N=O(n)=O(k^2)$,
and let $F_k:\{0,1\}^{N}\to\{0,1\}$ be given by $F_k(x)=f_k(Ex)$.
Since $E$ is full rank, $N\ge n=6k^2$, and so $N=\Theta(k^2)$.
By \Cref{thm:lift} and \Cref{thm:bcms}, every DNNF computing $\lnot F_k$ has at least
\[
\text{Cov}_0^{\text{m}}(F_k)
\ge \frac{\text{Cov}_0^{(P,Q)}(f_k)}{64n}
=2^{\Omega(k^2)}
\]
gates.
On the other hand, the construction in the proof of \Cref{lem:lift-upper-bound} gives a complete uOBDD computing $F_k$ with respect to any variable order of size
\[
N2^{O(k)}=2^{O(k)}.\qedhere
\]
\end{proof}

\section{Discussion: Optimality and a Technique Limitation}\label{sec:discussion}

Lower bounds against (structured) (d-)DNNF size are usually proven
using the connection to communication complexity \citep{bova2016knowledge}.
Here we observe that for this technique,
the separation in \Cref{thm:main-quasi}
between the structured d-DNNF
size of a function and its negation
is best possible.

Suppose $f$ has structured d-DNNF size $s$.
Then by the analogue of \Cref{thm:bcms} for structured d-DNNF,
$f^{-1}(1)$ has a fixed-partition tiling of size at most $s$ \citep{pipatsrisawat2010lower,bova2016knowledge}.
(Recall that a tiling is a rectangle cover whose rectangles are pairwise disjoint.)
But it is well known that if $f^{-1}(1)$ has a
fixed-partition tiling of size $s$, then
$f^{-1}(0)$ has a fixed-partition tiling with respect to the same partition of
size at most $2^{O(\log^2 s)}$
(e.g., see \citep{yannakakis1988expressing} or \citep[Exercise 1.2]{rao2020communication}).
But, the proof of \Cref{thm:main-quasi} indeed establishes a lower bound on the minimum size of a fixed-partition tiling of $f^{-1}(0)$ (in fact, it establishes a lower bound on a much more general object, even). Thus, \Cref{thm:main-quasi} proves the best possible separation that this technique could hope to show.

This suggests that if the separation is to be improved, new techniques are needed; we will need to move beyond rectangle covers, per se.
Essentially the same discussion applies to the problem of
unambiguous finite automata (UFA) complementation. There the best
separation known before this work was near-quadratic in the exponent \citep{GKY22},
and \Cref{cor:ufa} brings the gap up to the greatest possible fully quadratic gap that may be shown using the same technique.

This also suggests an interesting consequence of our exponential separation.
In particular, whereas the fixed-partition $1$- and $0$-tiling numbers
of every Boolean function are quasipolynomially related,
the multi-partition analogues can be exponentially separated, as demonstrated in our proof of \Cref{thm:main-exp}.
(In fact, the separation of the multi-partition measures can be taken to be $O(1)$ versus $2^{\Omega(n)}$.)
This was not previously known.
This is a substantial and possibly surprising difference between the fixed- and multi-partition settings.

\section{Corollaries}\label{sec:applications}

We now prove several corollaries of our main results.

\subsection{Internal negations}\label{sec:apps-internal-negation}

Recall that d-D circuits extend d-DNNFs by allowing internal NOT
gates~\citep{MO18}.
\citet{WH06} first proposed this extension in 2006 (under another name) and asked whether it is strictly more succinct than d-DNNF.
Several other works have proposed representations that are equivalent up to small polynomial changes in size \citep{JS11,BNAH23,ONNY25,GM25,GM27}.

Polynomial time model counting may still be performed on d-Ds~\citep{WH06}.
Thus the question may be viewed as asking whether internal negation can reduce representation
size while preserving this tractability.
\Cref{thm:main-exp} implies an exponential separation even when the d-D
circuit uses only a single NOT gate at the root, and even when the equivalent circuit may be
an arbitrary DNNF.
We restate \Cref{cor:intro-d-d} here for convenience.

\begin{corollary}[d-D Succinctness]\label{cor:apps-d-d}
For infinitely many $n\in \mathbb{N}$, there is a
Boolean function $f:\{0,1\}^n\to\{0,1\}$
such that $f$ is computable by a d-D circuit of size $O(n)$,
but every DNNF computing $f$ has size $2^{\Omega(n)}$.
\end{corollary}

\begin{proof}
Consider the function $\lnot f_G$ from the proof of \Cref{lem:exp-lower-bound}.
Take the d-DNNF from \Cref{prop:upper-bound} that has size $O(n)$ and computes $f_G$.
Wire the output gate to a NOT gate, and the resulting circuit is a d-D of size $O(n)$ that computes $\lnot f_G$.
But by \Cref{lem:exp-lower-bound}, any DNNF computing $\lnot f_G$ has size $2^{\Omega(n)}$.
\end{proof}

\subsection{Unambiguous read-once branching programs}\label{sec:apps-structured-witness}

Read-once branching programs are an important model of computation in computer science both theoretically and practically \citep{wegener2000branching}.
Previously, no superpolynomial separation between the uFBDD size of a Boolean function and its negation has been known.

It is well known that for every uFBDD there is an equivalent d-DNNF of size at most a constant factor greater \citep{amarilli2020connecting}.
Our proof of \Cref{prop:upper-bound} constructs a disjunction of three mutually exclusive OBDDs respecting different variable orders; this is in fact a uFBDD making at most two unambiguous nondeterministic guesses.
The following corollary is thus an immediate consequence of our proof of \Cref{thm:main-exp}.

\begin{corollary}
For infinitely many $n$, there is a Boolean function $f:\{0,1\}^n\to\{0,1\}$ such that $f$ is computable by a uFBDD of size $O(n)$ but any uFBDD computing $\lnot f$ has size $2^{\Omega(n)}$.
\end{corollary}

\begin{proof}
Consider the function $f_G$ from the proof of \Cref{lem:exp-lower-bound}.
The proof of \Cref{prop:upper-bound} constructs a uFBDD of size $O(n)$ computing $f_G$.
But by \Cref{lem:exp-lower-bound}, any DNNF computing $\lnot f_G$ has size $2^{\Omega(n)}$, and thus so does any uFBDD.
\end{proof}

The upper bound in \Cref{lem:lift-upper-bound} holds for every variable order.
Combining it with the DNNF lower bound in \Cref{thm:quasi-unpadded} gives the following corollary.

\begin{corollary}\label{cor:uobdd}
For infinitely many $n$, there is a Boolean function $f:\{0,1\}^n\to\{0,1\}$ such that $f$ is computable by a uOBDD of size $O(n)$ with respect to any variable order, but any uOBDD computing $\lnot f$ has size $2^{\Omega(\log^2(n))}$.
\end{corollary}

\begin{proof}
Take the padded function $f$ from the proof of \Cref{thm:main-quasi}.
For any order of its $n$ variables, use the uOBDD for $F_k$ given by \Cref{lem:lift-upper-bound} in the induced order on the original variables, skipping the added variables.
Its size is $2^{O(k)}=O(n)$.

By \Cref{fact:branching-to-dnnf}, any uOBDD computing $\neg f$ gives a DNNF of only a constant factor greater size.
The lower bound in \Cref{thm:main-quasi} therefore gives the required uOBDD lower bound.
\end{proof}

The only previous separation of the form in \Cref{cor:uobdd} was shown by \citet{vinall2024structured} and is weaker by $\log \log n$ factors in the exponent.

\subsection{Unambiguous finite automata and context-free grammars}\label{sec:apps-automata}

In this section we prove \Cref{cor:ufa}.
We first recall the necessary definitions.

\begin{definition}[UFAs]
A \emph{nondeterministic finite automaton} (NFA) $M$ is a tuple $(\Sigma,Q,q_0,F,\delta)$ such that $\Sigma$ is a finite set of symbols called the \emph{alphabet}, $Q$ is a finite set of \emph{states}, $q_0\in Q$ is the \emph{initial state}, $F\subseteq Q$ is the set of \emph{accept states}, and $\delta\subseteq (Q\times \Sigma )\times (Q)$ is the \emph{transition relation}.
On input $x\in \Sigma^*$, $M$ begins in the state $q_0$ and then reads the symbols of $x$ one at a time from left to right. When in state $q$ and a symbol $x_i$ is read, the machine moves to some state $q'$ such that $(q,x_i,q')\in \delta$. If there is no such $q'$, then that computation rejects. If after reading the whole input there is some sequence of moves such that the machine is in a state $q\in F$, then the machine accepts; otherwise it rejects.
The \emph{size} of an NFA is its number of states.
An \emph{unambiguous finite automaton} (UFA) is an NFA with the property that on any input, there is at most one sequence of moves leading to an accept state.
\end{definition}

The following fact is easy to prove from the definitions of UFAs and uOBDDs.

\begin{fact}\label{fact:uobdd-to-ufa}
For every complete uOBDD of size $s$ computing a Boolean function $f:\{0,1\}^n\to\{0,1\}$ and respecting the variable order $x_1,\ldots,x_n$, there is a UFA of size $s$ deciding the language $L=f^{-1}(1)\subseteq \{0,1\}^n$.
\end{fact}

\begin{definition}[(u)CFGs]
A \emph{context-free grammar} (CFG) $G$ is a tuple $(N,N_0,\Sigma,P)$ such that $N\cap \Sigma=\emptyset$, $N$ is a finite nonempty set of \emph{nonterminals}, $N_0\in N$ is the \emph{starting nonterminal}, $\Sigma$ is a finite nonempty set of symbols called the \emph{alphabet}, and $P\subseteq N\times (\Sigma \cup N)^*$ is a finite set of \emph{production rules} where $(S,T)\in P$ is written $S\to T$.
We use the usual definition of a parse tree and write $L(G)$ for the language generated by a CFG $G$.
The \emph{size} of a CFG $G=(N,N_0,\Sigma,P)$ is $\sum_{(S\to T)\in P}|T|$.
An \emph{unambiguous CFG} (uCFG) is one in which for every string there is at most one parse tree.
\end{definition}

We exploit the following observation which has appeared in a few forms before \citep{quimper2007decomposing,katsirelos2011weighted,amarilli_et_al-probabilistic-words}.

\begin{fact}\label{fact:cfg-to-dnnf}
For every CFG $G$ of size $s$ over alphabet $\{0,1\}$ and positive integer $n$, there is a DNNF of size $O(n^3s)$ computing the Boolean function $f:\{0,1\}^n\to\{0,1\}$ given by $f(x)=1$ iff $x\in L(G)$.
Moreover, if $G$ is a uCFG, then the DNNF is a d-DNNF.
\end{fact}

We may now prove \Cref{cor:ufa}, restated here for convenience.

\begin{corollary}\label{cor:ufa-8}
For infinitely many $s \in \mathbb{N}$, there exists an $n\in \mathbb{N}$ and a language $L\subseteq \{0,1\}^n$ decided by a UFA of size $s$ such that any CFG generating $\bar{L}=\{0,1\}^n\setminus L$
has size $2^{\Omega(\log ^2 (s))}$.
\end{corollary}

\begin{proof}
Take $F_k:\{0,1\}^n\to\{0,1\}$ as in the proof of \Cref{thm:quasi-unpadded}, with $n=\Theta(k^2)$.
By \Cref{lem:lift-upper-bound}, there is a complete uOBDD of size $2^{O(k)}$ computing $F_k$ and respecting the variable order $x_1,\ldots,x_n$.
Thus there is a UFA of size $s=2^{O(k)}$ deciding $L\coloneqq F_k^{-1}(1)\subseteq \{0,1\}^{n}$ by \Cref{fact:uobdd-to-ufa}.

Now suppose that there is a CFG of size $t$ generating $\bar L$.
By \Cref{fact:cfg-to-dnnf}, there is a DNNF of size $O(n^3t)$ computing $\neg F_k$.
Thus, by \Cref{thm:quasi-unpadded},
\[
n^3t\ge 2^{\Omega(k^2)}.
\]
Since $n=\Theta(k^2)$, we have $t=2^{\Omega(k^2)}$.
But $\log s=O(k)$, and so $t=2^{\Omega(\log^2 s)}$.
Finally, $L$ is nonempty and contains only words of length $n$.
Any accepting run must therefore visit at least $n+1$ distinct states,
since repeating a cycle would accept a word of a different length.
Thus $s\ge n+1$, and the values of $s$ are unbounded as $k$ grows.
\end{proof}

We note that \Cref{cor:ufa-8} could be made to exhibit a language of $n$-bit strings with UFA size $O(n)$ and quasipolynomially larger CFG size, using an analogous padding argument to that in the proof of \Cref{thm:main-quasi}.

In database theory, factorized representations describe sets of tuples
using shared unions and Cartesian products. Kimelfeld, Martens, and
Niewerth introduce an unnamed variant, identify it with grammars for
fixed-length languages, and discuss complementation as an operation on
these representations~\citep{KMN25}. Through their size-preserving
correspondence, \Cref{cor:ufa-8} gives a quasipolynomial lower bound
for complementing deterministic unnamed factorized relations, even when
the output need not be deterministic.

\subsubsection{Deterministic pushdown automata}\label{sec:apps-dpda}

\begin{definition}[DPDAs]
A \emph{deterministic pushdown automaton} (DPDA) $M$ is a tuple
$(\Sigma,Q,\Gamma,q_0,Z_0,F,\delta)$, where $\Sigma$ is a finite
\emph{input alphabet}, $Q$ is a finite set of \emph{states}, $\Gamma$ is a finite
\emph{stack alphabet}, $q_0\in Q$ is the \emph{initial state},
$Z_0\in\Gamma$ is the \emph{initial stack symbol}, $F\subseteq Q$ is the set
of \emph{accept states}, and the \emph{transition function} is a partial function
\[
\delta:Q\times(\Sigma\cup\{\epsilon\})\times\Gamma\rightharpoonup Q\times\Gamma^*.
\]
For every $q\in Q$ and $X\in\Gamma$, if $\delta(q,\epsilon,X)$ is defined,
then $\delta(q,a,X)$ is undefined for every $a\in\Sigma$.

On input $x\in\Sigma^*$, $M$ begins in state $q_0$ with only $Z_0$ on its stack.
If $\delta(q,a,X)=(p,w)$, the machine reads $a$ from the input, replaces the
top stack symbol $X$ by $w$, and moves from state $q$ to state $p$.
If $a=\epsilon$, no input symbol is read. The leftmost symbol of $w$ becomes
the top of the stack, and $w=\epsilon$ simply removes $X$.
No transition is possible when the stack is empty.
The machine accepts if its computation reaches an accept state after reading
the whole input; otherwise it rejects.
The \emph{size} of $M$ is
\[
|M|\coloneqq |Q|+|\Gamma|+\sum_{t\in\operatorname{dom}\delta}(1+|w_t|),
\]
where $\delta(t)=(p_t,w_t)$.
\end{definition}

We now prove \Cref{cor:intro-dpda}, restated here for convenience.
\begin{corollary}\label{cor:apps-dpda}
For infinitely many $s\in\mathbb{N}$, there exists an $n\in \mathbb{N}$ and a language
$L\subseteq\{0,1\}^n$ decided by a UFA of size $s$ such that any DPDA
deciding $L$ has size $2^{\Omega(\log^2 s)}$.
\end{corollary}

\begin{proof}
Take $F_k:\{0,1\}^n\to\{0,1\}$ and $L=F_k^{-1}(1)$ as in the proof of \Cref{cor:ufa-8}.
By that proof, $n=\Theta(k^2)$ and $L$ is decided by a UFA of size $s=2^{O(k)}$.
Now suppose that $L$ is decided by a DPDA $M$ of size $d$.
Then there is a DPDA of size
$d^{O(1)}$ deciding $\{0,1\}^*\setminus L$ \citep[proof of Theorem~2.42]{Sip13}.
We may then convert this DPDA into a CFG of size $d^{O(1)}$
generating the same language \citep[Lemma~2.27]{Sip13}.

By \Cref{fact:cfg-to-dnnf}, there is a DNNF of size $O(n^3d^{O(1)})$
computing $\neg F_k$.
Thus, by \Cref{thm:quasi-unpadded},
\[
n^3d^{O(1)}\ge 2^{\Omega(k^2)}.
\]
Since $n=\Theta(k^2)$, we have $d=2^{\Omega(k^2)}$.
But $\log s=O(k)$, and so $d=2^{\Omega(\log^2 s)}$.
\end{proof}

\subsection{Arithmetic circuits}\label{sec:apps-arithmetic}

Arithmetic circuits are a natural model for the computation of polynomials \citep{shpilka2010arithmetic}.
A \emph{monotone arithmetic circuit} computes a polynomial over an ordered
field such as $\mathbb{Q}$ or $\mathbb{R}$. Its inputs are indeterminates
or nonnegative constants, and its internal gates perform addition or
multiplication and have fan-in two. We say that the circuit is
\emph{syntactically multilinear} if the inputs to every multiplication
gate use disjoint sets of indeterminates.

Non-monotone arithmetic circuits can be exponentially smaller than
monotone arithmetic circuits, even for polynomials with nonnegative
coefficients~\citep{Val80,CDGM22,CFMSY25}.
Here we obtain a separation by taking the complement of the set of
monomials occurring in a polynomial. Observe that
$\prod_{i=1}^n(1+x_i)$ contains every multilinear monomial in
$x_1,\ldots,x_n$ with coefficient one, including the constant monomial.
Thus, if $p$ is multilinear and has $0/1$ coefficients, subtracting $p$ from this product
leaves exactly the multilinear monomials that do not occur in $p$.

We now prove \Cref{cor:intro-generating}, restated here for convenience.

\begin{corollary}\label{cor:apps-generating}
For arbitrarily large~$n$, there is a multilinear polynomial $p$ in
$x_1,\ldots,x_n$ with $0/1$ coefficients computable by a monotone
arithmetic circuit of size~$O(n)$ and satisfying the following.
If $q$ is a multilinear polynomial in the same indeterminates such that
a multilinear monomial occurs in $q$
if and only if it does not occur in $p$, then any monotone arithmetic
circuit computing $q$ has size $2^{\Omega(n)}$.
\end{corollary}

In particular, $\prod_{i=1}^n(1+x_i)-p$ has a circuit of size~$O(n)$
using just one subtraction, but requires monotone circuits of
size~$2^{\Omega(n)}$.

\begin{proof}
Let $f=f_G$ be the function from \Cref{lem:exp-lower-bound}.
We associate a monomial with each assignment to the $n$ variables
of $f$. Introduce indeterminates
$X_1,\bar X_1,\ldots,X_n,\bar X_n$ and, for $a\in\{0,1\}^n$, let
\[
m_a=\prod_{i:a_i=1}X_i\prod_{i:a_i=0}\bar X_i.
\]
Thus $m_a$ contains exactly one of $X_i$ and $\bar X_i$ for each $i$.
At $(X,\bar X)=(a,1-a)$, the monomial $m_a$ evaluates to one and
every other such monomial evaluates to zero. This will let us
pass from an arithmetic circuit to a Boolean circuit.

Define
\[
P=\sum_{a:f(a)=1}m_a
\qquad\text{and}\qquad
Q=\sum_{a:f(a)=0}m_a.
\]
Each assignment contributes to exactly one of these sums, so
\[
P+Q=\prod_{i=1}^n(X_i+\bar X_i).
\]

We first show that $P$ has a small monotone arithmetic circuit.
Recall the three OBDDs constructed in \Cref{prop:upper-bound}.
At a node reading bit $i$, let
$P_0$ and $P_1$ be the polynomials computed by its two successors.
Replace this node by $X_iP_1+\bar X_iP_0$, and replace the two terminals
by their respective constants. Each accepting path reads every variable,
so it contributes the monomial $m_a$ for its assignment $a$.
The OBDDs are deterministic and accept disjoint sets of assignments.
Thus, summing their outputs gives $P$, with coefficient one on every
monomial that occurs.
The resulting circuit has size $O(n)$.
It is also syntactically multilinear, since a bit read at a node is not
read again below that node.

Now set each $\bar X_i$ to one and rename $X_i$ to $x_i$. Call the
resulting polynomial $p$. Under this substitution, $m_a$ becomes
$\prod_{i:a_i=1}x_i$, so distinct assignments still give distinct
monomials. It follows that $p$ has $0/1$ coefficients. The substitution
also preserves the size and syntactic multilinearity of its circuit.
Applying the same substitution to $Q$ gives
$\prod_{i=1}^n(1+x_i)-p$, whose monomials are exactly the multilinear
monomials absent from $p$.

It remains to prove the lower bound. Let $q$ be as in the statement,
and suppose that a monotone arithmetic circuit of size $t$ computes
$q$. We will turn this circuit into a DNNF for $\neg f$ of size $O(nt)$.

Every monomial occurring in $q$ has a positive coefficient, since the
circuit is monotone. We may remove unused gates and simplify away
subcircuits computing zero. The remaining circuit is syntactically
multilinear. Indeed, if both inputs to a multiplication gate used the
same indeterminate, their product would contain a monomial in which
that indeterminate appears at least twice.
Since monomials cannot cancel, the output would also contain a monomial
in which that indeterminate appears at least twice, contradicting the
multilinearity of $q$.

We next restore the barred indeterminates. Write
\[
q=\sum_{a:f(a)=0}c_a\prod_{i:a_i=1}x_i,
\qquad c_a>0.
\]
The construction of \citet*[Lemma~3]{BZV24} gives a monotone arithmetic
circuit of size $O(nt)$ over the same ordered field for the polynomial
\[
\widetilde Q=\sum_{a:f(a)=0}c_a m_a.
\]
Thus each monomial of $q$ is replaced by its corresponding assignment
monomial $m_a$, with its coefficient unchanged. In particular,
$\widetilde Q$ contains exactly the monomials of $Q$. Moreover, the
inputs to each multiplication gate use disjoint sets of pairs
$\{X_i,\bar X_i\}$.

We can now replace addition by OR, multiplication by AND, positive
constants by true, and $X_i,\bar X_i$ by the literals $x_i,\neg x_i$.
Since all coefficients are positive, the resulting Boolean circuit
accepts an assignment $a$ exactly when $m_a$ occurs in $Q$, that is,
when $f(a)=0$.

The disjointness of the pairs $\{X_i,\bar X_i\}$ at multiplication gates
ensures that the resulting AND gates are decomposable. Thus we have
obtained a DNNF for $\neg f$ of size $O(nt)$.

By \Cref{lem:exp-lower-bound}, this DNNF has size $2^{\Omega(n)}$.
Hence $nt\ge 2^{\Omega(n)}$, and so $t\ge 2^{\Omega(n)}$, as required.
\end{proof}

\subsection{Probabilistic circuits}\label{sec:apps-probabilistic}

We work with probabilistic circuits on Boolean variables. Their input
gates compute functions of a single variable, and their other gates
compute weighted sums or products~\citep{choi2020probabilistic}.
We use fan-in two sums and products and define size as the number of gates.
We call a circuit \emph{monotone} when all its weights and input
functions are nonnegative.

The properties of DNNFs extend naturally here. A product is
decomposable when its inputs use disjoint sets of variables, and a sum
is deterministic when its summands have disjoint supports. Structured
decomposability requires the products to respect a common variable tree.
These properties make various probabilistic inference tasks
tractable~\citep{vergari2021compositional,de2021compilation}.

To see how our results apply, consider a small d-DNNF and the uniform
distribution on the assignments it rejects. This is the distribution
obtained by starting with the uniform distribution on all assignments
and conditioning on rejection. Its normalization constant is simply
the total number of assignments minus the number accepted by the
d-DNNF. We can compute a marginal probability in the same way: count
all completions of the partial assignment, subtract those accepted by
the d-DNNF, and divide by the normalization constant.
The d-DNNF also gives a small monotone decomposable probabilistic
circuit $C$ computing the indicator of its accepted assignments.
The following corollary shows that representing the uniform
distribution on $C^{-1}(0)$ can require exponentially larger
monotone decomposable circuits. If we require $C$ to be structured,
we obtain a quasipolynomial gap.
We now prove \Cref{cor:intro-probabilistic}, restated here for convenience.

\begin{corollary}\label{cor:apps-probabilistic}
There are monotone decomposable probabilistic circuits $C$ for which the
uniform distribution $p$ on $C^{-1}(0)$ has the following size gaps:
\begin{enumerate}
\item[(i)] For arbitrarily large $n$, $C$ has $n$ variables and size $O(n)$, while every monotone decomposable circuit for $p$ has size $2^{\Omega(n)}$.
\item[(ii)] For arbitrarily large $s$, $C$ is structured and has size $O(s)$, while every monotone decomposable circuit for $p$ has size $s^{\Omega(\log s)}$.
\end{enumerate}
\end{corollary}

\begin{proof}
We first prove part (i). Take $F=f_G$ from \Cref{lem:exp-lower-bound}.
By \Cref{prop:upper-bound}, $F$ has a d-DNNF of size $O(n)$.
In this d-DNNF, replace each literal by its $0/1$ indicator, each AND
by multiplication, and each OR by addition. At an OR gate, determinism
ensures that at most one input is $1$, so addition computes the same
Boolean value as OR. Thus the resulting circuit $C$ computes $F$
exactly. Its size is unchanged, and decomposability is preserved.
In particular, $C$ is a monotone decomposable probabilistic circuit
of size $O(n)$.

We next form the distribution $p$. The empty independent set gives
an assignment on which $F$ is zero, so $K=|F^{-1}(0)|$ is positive.
Since $C$ computes the indicator of $F^{-1}(1)$, the function $1-C$
is $1$ on $F^{-1}(0)$ and $0$ elsewhere. It follows that
\[
 p(x)=\frac{1-C(x)}{K}
\]
is the desired uniform distribution. One subtraction and multiplication
by the positive constant $1/K$ therefore give a decomposable
representation of $p$ with only constant overhead.

It remains to prove the lower bound. Suppose that a monotone
decomposable circuit computes $p$. We will turn it into a DNNF
computing $\neg F$. First replace each input function by the indicator
of the assignments on which it is positive. Since an input function
depends on only one Boolean variable, this indicator is a literal or
a constant. Next delete the zero-weight summands, replace sums by
OR, and replace products by AND.

To see why this works, observe that a sum of nonnegative terms is
positive exactly when at least one term is positive. Likewise, a
product of nonnegative terms is positive exactly when all its factors
are positive. Thus, at each gate, the new circuit records whether
the value of the original gate is positive. At the output, it is
therefore $1$ exactly on the support of $p$, which is $F^{-1}(0)$.
The transformation introduces no new variables into any subcircuit,
so the AND gates are still decomposable. After simplifying any
constant gates, we have obtained a DNNF for $\neg F$ with only
constant overhead. By \Cref{lem:exp-lower-bound}, this DNNF has size
$2^{\Omega(n)}$, so the circuit for $p$ must also have size
$2^{\Omega(n)}$. This proves part (i).

For part (ii), we apply the same construction to $F_k$ from
\Cref{thm:quasi-unpadded}. Recall from its proof that $F_k(x)=f_k(Ex)$.
Since $E$ is surjective, a zero of $f_k$ has a preimage that is a zero
of $F_k$, so the uniform distribution is again well defined.
The construction preserves structure, giving a monotone
structured decomposable circuit $C$ of size $2^{O(k)}$. The same
argument turns any monotone decomposable circuit for $p$ into a DNNF
for $\neg F_k$ with only constant overhead. By
\Cref{thm:quasi-unpadded}, every such circuit for $p$ therefore has
size $2^{\Omega(k^2)}$. Fix a sufficiently large constant $A$ and set
$s=\lceil 2^{Ak}\rceil$. Then $C$ has size $O(s)$, while the lower
bound is $2^{\Omega(k^2)}=s^{\Omega(\log s)}$, as required.
\end{proof}

\section{Conclusion}

We have presented a resolution of the long-standing open question on polynomial closure of d-DNNF under negation.
We provide an optimal unconditional exponential separation, a quasipolynomial separation for structured inputs, and an elementary conditional proof that polynomial-time negation of d-DNNFs is impossible unless $\NP=\RP$.
We discussed the techniques used and their limits.
We also presented corollaries of our results making progress on questions of negation and complementation for a range of models of computation.

Our work leaves open several directions.
\begin{itemize}
\item Does every Boolean function with a structured d-DNNF of size $s$ admit a DNNF of size $s^{O(\log s)}$ for its negation, or can the separation be larger? In particular, is an exponential separation in $s$ possible? Improving the lower bound would require techniques beyond the rectangle-cover approach used here.
\item What is the maximum separation between the UFA size of a language and its complement? An exponential gap remains between the known lower and upper bounds. Improving the lower bound would require techniques beyond the rectangle-cover approach used here.
\item Given that d-DNNF is less succinct than d-D, is there any natural query or transformation that is tractable on d-DNNFs but intractable on d-D? We are not aware of any.
\item Can one show any strong lower bound on the d-D size of an explicit Boolean function? We are not aware of any.
\item Given that our conditional argument only rules out efficient algorithms negating general d-DNNFs, we wonder if there is also such a simple conditional argument ruling out efficient algorithms negating structured d-DNNFs.
\end{itemize}

\newpage
\appendix

\section{Tail bounds}\label[appendix]{app:chernoff}

We need only the Chernoff Bound, whose statement we recall here.

\begin{theorem}[Chernoff Bound]
Let $X_1,\ldots,X_n$ be independent random variables taking values in $\{0,1\}$.
Let $X=\sum_{i=1}^nX_i$ and $\mu=\mathbb{E}[X]$.
Then for any $\delta\in (0,1)$, $\mathbb{P}\left[X\le (1-\delta)\mu\right]\le e^{-\delta^2\mu /2}$.
\end{theorem}

\section{Sufficient explicit expanders}\label[appendix]{app:expanders}

We establish the existence of suitable explicit expanders. We first recall \Cref{prop:suitable-expanders}.

\begin{proposition}
There is an absolute constant $\gamma\in (0,1)$ and a deterministic polynomial-time algorithm $A$ such that, for all even $n\ge 6$, on input $1^n$, $A$ outputs a simple $3$-regular balanced-cut $\gamma$-edge expander $G=(V,E)$ with $|V|=n$ together with a proper $3$-edge-coloring of $G$.
\end{proposition}

\begin{proof}
\citep[Theorem~2.3 of the full version]{cs2024conditional} construct (based on \citet[Theorem 1.3]{alon2021explicit}) for all even $n\ge 6$ explicit simple $3$-regular bipartite graphs with expansion across all cuts, so indeed balanced cuts.
Since the graphs are $3$-regular and bipartite, they are $3$-edge-colorable by K\"onig's Theorem (see, e.g., \citep[Proposition 5.3.1]{diestel2017}).
Moreover, minimum edge colorings in bipartite graphs may be found in deterministic polynomial time \citep{cole1982edge}.
\end{proof}

\section{Sufficient explicit matrices}\label[appendix]{app:suitable-matrices}

We now construct explicit matrices with the rank property used in
\Cref{lem:existence-of-E}.
We want a full rank matrix whose rank decreases by at most three
when we keep any set of at least a third of its columns.
To obtain such matrices, we use a connection to error-correcting codes.

\begin{lemma}\label{lem:encoder}
There is a deterministic polynomial time algorithm which, on input
$1^n$ for any sufficiently large $n$, outputs a full rank matrix
$E\in\mathbb{F}_2^{n\times N}$ with $N=O(n)$ such that for any
$A\subseteq[N]$ with $|A|\ge N/3$, $\operatorname{rank} E_A\ge n-3$.
\end{lemma}

\begin{proof}
We first take a binary linear code of dimension $n$, length $N=O(n)$,
and minimum distance at least $3N/8$ from \citet[Theorem~1.1]{tashma},
whose generator matrix may be constructed in deterministic polynomial time.
Let $E\in\mathbb{F}_2^{n\times N}$ be this full rank generator matrix.
Thus each message $a\in\mathbb{F}_2^n$ is encoded as the codeword $a^\top E$.
In particular, since the zero vector is a codeword, every nonzero codeword
has at least $3N/8$ ones.

Now fix any $A\subseteq[N]$ with $|A|\ge N/3$.
Suppose that $\operatorname{rank} E_A\le n-4$.
By rank--nullity, there are four linearly independent messages
$a_1,\ldots,a_4\in\mathbb{F}_2^n$ with $a_i^\top E_A=0$.
Their codewords $a_i^\top E$ are therefore all zero on $A$.
Moreover, these four codewords are linearly independent:
since $E$ is full rank, a linear combination of the codewords can be zero
only if the same linear combination of the messages is zero.

Let $W$ be the span of these four codewords.
Because the code is linear, all $16$ vectors in $W$ are codewords,
and all of them are zero on $A$.
Write these $16$ codewords as the rows of a table with $N$ columns.
We will count the ones in this table in two ways to obtain a contradiction.

First count by rows.
There are $15$ nonzero rows, each of which contains at least $3N/8$ ones.
Thus the table contains at least $15\cdot 3N/8$ ones.

Next count by columns.
Every column indexed by $A$ is entirely zero.
We claim that each remaining column contains at most eight ones.
To see this, consider a column $j$ that contains a one, and choose
$w\in W$ with $w_j=1$.
Adding $w$ pairs each $c\in W$ with $c+w\in W$.
The two codewords in each pair have opposite bits in coordinate $j$.
Thus exactly one codeword in each of the eight pairs has a one in that
coordinate, so the column contains exactly eight ones.

Since only the $N-|A|\le 2N/3$ columns outside $A$ can contain ones,
the table contains at most $8\cdot 2N/3$ ones.
Combining the two counts gives
\[
 \frac{45N}{8}=15\cdot\frac{3N}{8}
 \le 8\cdot\frac{2N}{3}=\frac{16N}{3},
\]
which is a contradiction since $45/8>16/3$.
Therefore $\operatorname{rank} E_A\ge n-3$, as desired.
\end{proof}

\section*{Use of AI}\label{sec:use-of-ai}

The main idea for the exponential separation (namely defining $f_G$) was produced by AI.
Upon seeing it, the authors wrote their own proof of the result which they find simpler and more intuitive than that given by the AI.

A quasipolynomial separation for a structured input was initially output by AI using many pages and rehashing ideas from other papers.
The authors then distilled the key novel idea, namely the multi-partition lifting lemma,
and wrote a new, in their opinion, simpler proof for it.

The writing in this paper is the authors'. The authors take full responsibility for the correctness of the paper.

\clearpage
\input{main.bbl}

\end{document}

%% file: main.bbl
\providecommand{\etalchar}[1]{$^{#1}$}